\documentclass[aps,prd,reprint,superscriptaddress,amsmath,amssymb,
  longbibliography,nofootinbib,floatfix]{revtex4-2}

\usepackage[T1]{fontenc}
\usepackage{tabularx}
\usepackage{graphicx}
\usepackage{booktabs}
\usepackage{makecell}
\usepackage{orcidlink}
\usepackage{hyperref}
\hypersetup{hidelinks,pdftitle={MeV Spectral Features from Electron Landau Transitions in Magnetar Environments},
  pdfauthor={Nissim Fraija and Peter Veres}}

\newcommand{\be}{\begin{equation}}
\newcommand{\ee}{\end{equation}}
\newcommand{\bary}{\begin{eqnarray}}
\newcommand{\eary}{\end{eqnarray}}

\begin{document}

\title{MeV Spectral Features from Electron Landau Transitions in Magnetar Environments}

\author{Nissim Fraija\,\orcidlink{0000-0002-0173-6453}}
\email{nifraija@astro.unam.mx}
\affiliation{Instituto de Astronom\'ia, Universidad Nacional Aut\'onoma de M\'exico, Circuito Exterior, C.U., A. Postal 70-264, 04510 Mexico City, Mexico}
\author{Peter Veres\,\orcidlink{0000-0002-2149-9846}}
\email{peter.veres@uah.edu}
\affiliation{Department of Space Science, University of Alabama in Huntsville, Huntsville, AL 35899, USA}
\affiliation{Center for Space Plasma and Aeronomic Research, University of Alabama in Huntsville, Huntsville, AL 35899, USA}

\begin{abstract}
Electron Landau transitions in supercritical magnetic fields
can produce spectrally concentrated MeV emission. We investigate
their relativistic kinematics, excitation requirements,
recoil-electron accumulation, and local direct transmission
in a prescribed uniform-field slab.
For $B=10^{15}\ {\rm G}$, the fundamental transition emits
axial photons of $1.70\ {\rm MeV}$ at zero initial parallel
momentum. Parallel Lorentz factors $\gamma=3$--$4$ shift
their energies to approximately $9.9$--$13.4\ {\rm MeV}$
in the local source frame. Near the magnetic axis,
compensation between the intrinsic angular dependence
and the Doppler shift reduces the energy variation.
Using an isolated-resonance kernel, an illustrative
recoil-only configuration retains approximately 96 per cent
of the photons in the local $7$--$22\ {\rm MeV}$ band
at an emission time of $1\ {\rm ms}$. A separate,
depth-averaged configuration incorporating Coulomb excitation
and a prescribed cold hydrogen target retains approximately
88 per cent.
At the same magnetic field, a Galactic benchmark with
$\gamma=1$, emitting area $6.5\times10^{11}\ {\rm cm^2}$,
thickness 50~m, and duration 1~s yields a local axial direct
isotropic-equivalent luminosity of approximately
$2.0\times10^{37}\ {\rm erg\,s^{-1}}$ near 1.70~MeV.
The estimate includes the emitted circular polarization and
a correlated natural-width profile. It is a partial-opacity
upper bound at fixed emission, populations, and retained kernel;
ballistic primary pairs reduce it by about 2 per cent. The required excitation power
is compatible with a millisecond-magnetar energy budget
under an explicit coupling condition.
An illustrative observer-frame normalization at this
luminosity scale, sustained for 10~s at 1~kpc, gives
a line fluence of approximately
$1.7\times10^{-6}\ {\rm erg\,cm^{-2}}$, comparable to
several historical sub-MeV line reports.
Increasing the excitation rate at fixed geometry raises
the recoil opacity and restricts efficient direct escape.
GRB~221009A illustrates an unfavourable high-luminosity
application of this fixed-geometry local model.
\end{abstract}

% Keywords retained from the source: acceleration of particles -- radiation mechanisms: non-thermal -- gamma-ray burst: general  -- stars: magnetars

\maketitle

\section{Introduction}

Magnetar environments provide a natural setting for investigating
how strong magnetic fields shape the production and propagation
of radiation. Spectral features can probe the field strength,
particle populations, and interactions in these environments.
Proton cyclotron features were predicted in thermal spectra of
ultramagnetized neutron stars (NSs) \citep{2001ApJ...560..384Z}, and an
absorption feature reported during a burst precursor from
SGR~1806--20 was interpreted as a proton cyclotron resonance
\citep{2002ApJ...574L..51I}. For magnetar bursts,
\citet{2006ApJ...637..466N} calculated atmospheric radiative
transfer including vacuum polarization, electron and proton
scattering, and free--free absorption, examining both the proton
cyclotron line and an absorption-like feature associated with
vacuum polarization. Complementary studies investigated hard
spectral components produced by resonant Compton upscattering
\citep{2007Ap&SS.308..109B} and the modification of surface
X-ray spectra by resonant scattering in the magnetosphere
\citep{2008MNRAS.386.1527N}.

Historical gamma-ray burst (GRB) spectroscopy provides additional
precedents for line formation in magnetized NS environments. Features reported in Ginga observations were interpreted as cyclotron absorption
\citep{1988Natur.335..234M}, motivating theoretical studies of
resonant line formation \citep{1989ApJ...344L...1A}.
\citet{1991PhRvL..66.1395M} considered absorption in a
radiation-driven wind, while \citet{1998ApJ...493..154I}
obtained both absorption-like and emission-like features in
an outflow. Their calculations showed that magnetic-field
and velocity gradients need not erase narrow structures
under the conditions considered.
\citet{1999ApJ...524..772F} fitted the reported features in
GRB~870303 with resonant cyclotron transfer models, exploring
electron column density, magnetic-field orientation, and
viewing geometry. Developed largely within Galactic
NS interpretations of GRBs, with fields of order
$10^{12}$~G, these studies provide physical precedents for
assessing spectral-feature formation and survival. Their
application to individual events remains tied to the
observational uncertainties and source assumptions of
those historical interpretations.

Electron Landau transitions in magnetic fields above the
quantum critical field $B_c$ provide a mechanism for producing
high-energy photons. Their radiative properties and the
associated resonant scattering processes have been studied
in detail \citep{2005ApJ...630..430B,2014PhRvD..90d3014G}.
In this regime, the linear cyclotron energy scale
$\hbar eB/(m_ec)$ cannot generally be identified with the
photon energy of a fundamental radiative decay. Here,
$B$ is the magnetic-field strength, $\hbar$ is the reduced
Planck constant, $e$ is the magnitude of the electron charge,
$m_e$ is the electron mass, and $c$ is the speed of light. Relativistic energy--momentum conservation introduces
a dependence on electron recoil and emission angle,
while motion along the magnetic field introduces
additional Doppler shifts.

The formation of photons at a characteristic energy is
only one requirement for an escaping spectral feature.
Its survival also depends on the particle populations
and optical depths encountered during propagation.
Landau de-excitation produces ground-state recoil
electrons that can subsequently interact with the
radiation, linking the excitation supply to the
local opacity. Pair creation and radiative cascades
can further modify the particle populations in magnetar
environments \citep{2025ApJ...991..178H}.
The connection between photon production and attenuation
is therefore central to assessing the luminosity that
can escape while retaining a concentrated spectral component.

In this work, we investigate the relativistic kinematics
and local direct transmission of photons from the
fundamental electron Landau transition in a prescribed
uniform-field slab, accounting for the associated recoil
population. We examine the dependence on excitation rate,
particle distributions, and geometry, and assess the
direct luminosity and energy supply of a favourable
Galactic magnetar benchmark. The MeV feature reported
in GRB~221009A \citep{2024Sci...385..452R} provides a
high-luminosity test of the limits of a fixed-geometry
extension. Our scope is local formation and direct escape.  The paper is organized as follows. Section~\ref{sec:kinematics} presents the relativistic kinematics of the fundamental Landau transition
and examines its angular dependence and energy dispersion. Section~\ref{sec:recoil} derives the recoil-electron
population and develops the finite-time model for
resonant attenuation in a uniform slab. Section~\ref{sec:local_results} presents the reference
local transmission results. Section~\ref{sec:Physical_interpretation} discusses the physical interpretation and astrophysical implications,
including excitation and energy supply, the favourable Galactic magnetar benchmark, and the limits of direct escape at high luminosities. Section~\ref{sec:conclusions} summarizes our conclusions.

\section{Kinematics of the fundamental transition}
\label{sec:kinematics}

We consider radiative de-excitation of an electron from the first
excited Landau level to the ground state in a locally uniform
magnetic field. Our purpose is to determine the photon energy
and its dependence on the electron motion and emission direction.
The transition rates and resonant scattering physics are discussed
in \citet{2005ApJ...630..430B} and \citet{2014PhRvD..90d3014G}.
Throughout this section, we neglect radiative corrections to
the Landau energies and photon dispersion.

\subsection{Reference frames}
\label{sec:frames}

We adopt the quantum critical magnetic field $B_c=m_e^2c^3/(e\hbar)\simeq4.41\times10^{13}$~G \citep{2014PhRvD..90d3014G} and define $b=B/B_c$. We use the electron rest energy $m_ec^2\simeq0.511$~MeV. The total electron energy, including its rest energy, in Landau level $n=0,1,2,\ldots$ is

\begin{equation}
\mathcal{E}_n(p_\parallel)= m_ec^2
\sqrt{1+2nb+
\left(\frac{p_\parallel}{m_ec}\right)^2},
\label{eq:landau_energy}
\end{equation}
where $p_\parallel$ is the momentum parallel to the magnetic
field. An asterisk denotes the frame in which the initial excited
electron has zero parallel momentum, $p_{\parallel,i, \ast}=0$.
The subscripts $i$ and $f$ denote the initial and final
electron states, respectively. For $n=1$, we define
$a\equiv\mathcal{E}_{i, \ast}/(m_e c^2)=\sqrt{1+2b}$,
the initial electron energy in the zero-parallel-momentum
frame normalized to its rest energy.

The local source frame is related to this frame by a boost
along the magnetic field. We denote the boost velocity by
$\beta c$ and its Lorentz factor by
$\gamma=(1-\beta^2)^{-1/2}$, taking $\beta\geq0$.
The initial electron therefore has energy
$\gamma a m_ec^2$ and parallel momentum
$\gamma\beta a m_ec$ in the local source frame.
Thus, $\gamma$ describes the parallel boost; the total
electron energy in units of $m_ec^2$ is $\gamma a$.  Photon directions relative to the magnetic field are denoted
by $\theta_\ast$ and $\theta$ in the initial zero-parallel-momentum
frame and the local source frame, respectively. 
The Doppler factor for photons propagating at an angle
$\theta$ to the magnetic field in the local source frame
is $D(\theta)=[\gamma(1-\beta\cos\theta)]^{-1}$.
We denote its forward value by
$D\equiv D(0)=\gamma(1+\beta)=\gamma+\sqrt{\gamma^2-1}$,
corresponding to $\theta_\ast=\theta=0$.

\subsection{Emission and absorption energies}
\label{sec:emission_absorption}

\subsubsection{Emission energies}

For the fundamental transition $n=1\rightarrow0$, conservation
of energy and parallel momentum in the starred frame gives $a=\epsilon_\ast+
\sqrt{1+\epsilon_\ast^2\cos^2\theta_\ast}$, where $E_\ast$ is the emitted photon energy in the initial zero-parallel-momentum frame and
$\epsilon_\ast=E_\ast/(m_e c^2)$ is its dimensionless counterpart.  Conservation of parallel momentum requires $p_{\parallel,i, \ast}=p_{\parallel,f,\ast}+(E_\ast/c)\cos\theta_\ast$.
Since $p_{\parallel,i, \ast}=0$, the final electron recoils
with parallel momentum $p_{\parallel,f, \ast}=-E_\ast\cos\theta_\ast/c$. Solving for the emitted photon energy yields

\begin{equation}
E_\ast(\theta_\ast)
=
m_ec^2\,
\frac{2b}
{a+\sqrt{1+2b\cos^2\theta_\ast}}.
\label{eq:decay_energy}
\end{equation}

The emitted photon energy depends on direction through
the parallel recoil of the final electron. For emission
along the magnetic field ($\theta_\ast=0$), the denominator
in equation~(\ref{eq:decay_energy}) reduces to $2a$, yielding
$E_\ast(0)=m_e c^2 b/a$. In this case, part of the available
transition energy is retained as kinetic energy of the
recoiling electron. For perpendicular emission
($\theta_\ast=\pi/2$), the parallel recoil vanishes, and
$E_\ast(\pi/2)=m_e c^2\,2b/(a+1)=m_e c^2(a-1)$,
where we have used $2b=a^2-1$. The photon therefore
carries the full energy difference between the two
Landau levels at zero parallel momentum.
For $B=10^{15}$~G, we obtain $b\simeq22.7$ and $a\simeq6.81$,
giving $E_\ast(0)\simeq1.70$~MeV and
$E_\ast(\pi/2)\simeq2.97$~MeV.

\subsubsection{Absorption energies}
We now consider resonant absorption of a photon by an
electron initially at rest in the ground Landau level,
exciting it from $n=0$ to $n=1$. Let $E_{\rm res}$ denote the photon energy required for
this transition and $\vartheta$ its propagation angle
relative to the magnetic field, both measured in the
initial rest frame of the absorbing electron. Defining
$\epsilon_{\rm res}=E_{\rm res}/(m_e c^2)$, conservation
of energy and parallel momentum gives
$1+\epsilon_{\rm res}
=\sqrt{1+2b+\epsilon_{\rm res}^2\cos^2\vartheta}$.
Solving for the resonant photon energy yields

\begin{equation}
E_{\rm res}(\vartheta)
=
m_ec^2\,
\frac{2b}
{1+\sqrt{1+2b\sin^2\vartheta}}.
\label{eq:absorption_energy}
\end{equation}
Its axial value is
$E_{\rm res}(0)=b m_ec^2\simeq11.6\,{\rm MeV}$ at
$B=10^{15}\,{\rm G}$.
This differs from the axial decay energy because the two
expressions refer to different initial electron states.
The inverse of a particular decay involves the corresponding
recoiling ground-state electron.

\subsubsection{Transformation to the local source frame}

We now return to the emitted photons and transform their
energies and propagation directions from the initial
zero-parallel-momentum frame to the local source frame.
This transformation accounts for the motion of the
emitting electron along the magnetic field. The photon energy and direction transform according to $E=\gamma E_\ast(1+\beta\cos\theta_\ast)$ with $\cos\theta=\frac{\cos\theta_\ast+\beta}{1+\beta\cos\theta_\ast}$. Equivalently, defining
$A(\theta)=\gamma a(1-\beta\cos\theta)$, the emitted energy
in the local source frame is
\begin{equation}
E(\theta)
=
m_ec^2\,
\frac{2b}
{A(\theta)+
\sqrt{A^2(\theta)-2b\sin^2\theta}}.
\label{eq:local_energy}
\end{equation}
For forward emission, the photon energy becomes
$E(0)=D E_\ast(0)$.
At $B=10^{15}\,{\rm G}$ and $\gamma=4$, this yields $E(0)\simeq13.4\,{\rm MeV}$.

In the absence of an additional bulk Doppler shift and for photons escaping to a distant observer, the measured
energy is $E_{\rm obs}=g_{\rm gr}E/(1+z)$, where $g_{\rm gr}$
is the gravitational energy-shift factor and $z$ is the
cosmological redshift.  The quoted values of $E_\ast$, $E_{\rm res}$, and $E$ refer to their respective frames defined above. Gravitational and cosmological shifts must be applied to the local
source-frame energy $E$ when comparing with observations.

For comparison, consider fundamental resonant Compton scattering by a ground-state electron moving along the magnetic field with speed $\beta_{\rm sc}c$ and Lorentz factor $\gamma_{\rm sc}$ in
the local source frame. The subscript $\mathrm{sc}$ denotes
scattering. For head-on incidence at resonance, the incident
photon has energy $b m_e c^2$ in the initial rest frame of the
electron. A photon backscattered through $\pi$ in that frame, with the
electron returning to $n=0$, has energy $bm_ec^2/(1+2b)$.
In the local source frame it propagates along the electron's
initial velocity with energy
\begin{equation}
\frac{E_{\rm sc}}{m_ec^2}
=\gamma_{\rm sc}(1+\beta_{\rm sc})\frac{b}{1+2b}
\simeq \gamma_{\rm sc}\frac{2b}{1+2b}
\label{eq:resonant_compton_limit}
\end{equation}
for $\gamma_{\rm sc}\gg1$ \citep{2019MNRAS.486.3327H}.
At $b\gg1$, this forward energy approaches
$\gamma_{\rm sc}m_ec^2$. Recoil sets the energy scale, as in
the Klein--Nishina limit. The cyclotron resonance enhances the
scattering cross section and selects the incident photon energy
in the electron rest frame.

For the spontaneous decay considered here, the initial excited
electron has local energy $\mathcal{E}_i=a\gamma m_ec^2$.
Using $D=\gamma(1+\beta)$ and $a^2=1+2b$, its axial photon
energy can likewise be written as
$E(0)/\mathcal{E}_i=(1+\beta)b/(1+2b)$.
This ratio approaches unity for $\gamma\gg1$ and $b\gg1$.
Here $\gamma$ describes the parallel boost of the excited
electron, whereas $\gamma_{\rm sc}$ refers to the ground-state
electron before scattering.

\subsection{Angular sensitivity and population dispersion}
\label{sec:angular_dispersion}

We now examine how the emitted photon energy varies with
direction near the magnetic-field axis and with small
variations in magnetic-field strength and electron parallel
motion. This analysis identifies the conditions under which
the emission can remain concentrated in energy and estimates
the dispersion introduced by variations in the source
parameters. Writing $E_0=E(0)=m_ec^2Db/a$, expansion of equation~\eqref{eq:local_energy}
near the forward direction, with $\theta$ expressed in
radians, gives

\begin{equation}
\frac{E(\theta)}{E_0}
=
1+\frac{1}{4}
\left(1-\frac{D^2}{a^2}\right)\theta^2
+\mathcal{O}(\theta^4).
\label{eq:angular_expansion}
\end{equation}
The intrinsic angular dependence of the transition energy
can locally compensate for the Doppler shift near the
magnetic-field axis. At $D=a$, corresponding to
$\gamma=(a+a^{-1})/2\simeq3.48$ for $B=10^{15}$~G,
the quadratic term in equation~\eqref{eq:angular_expansion} vanishes, and the
leading angular variation is of order $\theta^4$.
This compensation favours a concentration of photon
energies near the forward direction, but does not imply
angle-independent emission.  For the fiducial parameters $B=10^{15}\,{\rm G}$ and $\gamma=4$,
the photon energies are $13.4$, $13.4$, and
$13.2\,{\rm MeV}$ at $\theta=0^\circ$, $5^\circ$, and
$10^\circ$, respectively.
The decreases relative to the axis are approximately
0.098 and 1.10 per cent at $5^\circ$ and $10^\circ$,
respectively, evaluated before rounding the energies.

\begin{figure*}[!t]
\centering
\includegraphics[width=0.9\textwidth]{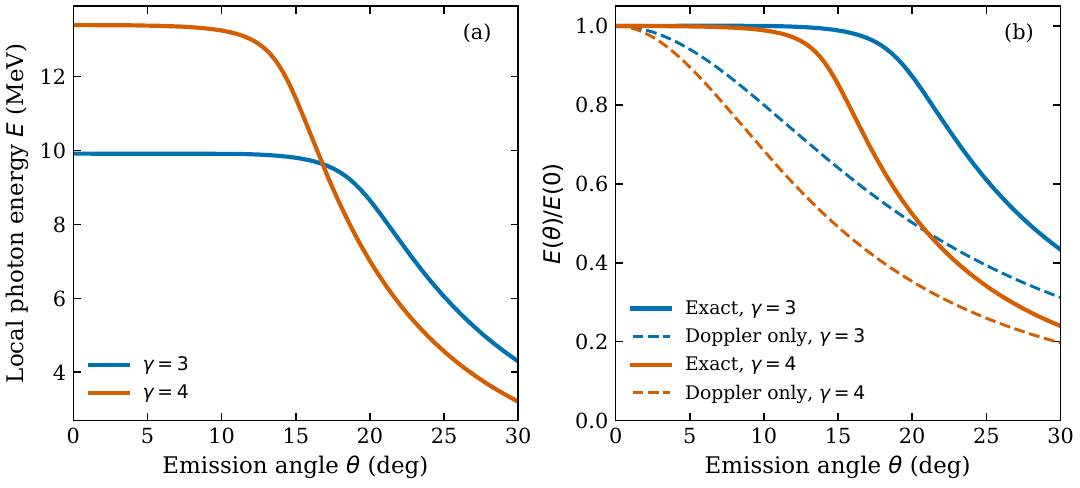}
\caption{Angular dependence of fundamental Landau-transition emission at $B=10^{15}$~G. (a) Exact photon energy in the local source frame for initial parallel Lorentz factors $\gamma=3$ and 4. (b) Energy normalized to its axial value. Solid curves include both the intrinsic angular dependence of the transition energy and the Lorentz transformation. Dashed curves in panel~(b) show the diagnostic Doppler-only dependence $D(\theta)/D(0)$, obtained by holding the photon energy in the zero-initial-parallel-momentum frame fixed at its axial value. The exact curves show reduced angular variation near the field direction. Angles and energies refer to the local source frame; cosmological and gravitational shifts are not included.}
\label{fig:angular_kinematics}
\end{figure*}

Figure~\ref{fig:angular_kinematics} illustrates the angular
dependence of the emitted energy for $\gamma=3$ and 4.
Compared with the Doppler-only reference, the exact transition
kinematics produce a much weaker energy variation near the
magnetic-field direction. This behaviour results from the
compensation between the intrinsic angular dependence of the
transition energy and the Doppler shift. At larger angles,
the photon energy decreases appreciably, restricting this
kinematic concentration to a finite range of viewing directions.

Dispersion in the magnetic field and electron parallel motion
also broadens the photon distribution. For small, independent
fluctuations about the fiducial values, evaluated on axis,
linear error propagation gives
\begin{equation}
\left(\frac{\sigma_E}{E_0}\right)^2
\simeq
\left[
\frac{1+b}{1+2b}\frac{\sigma_B}{B}
\right]^2
+
\left[
\frac{\sigma_\gamma}{\sqrt{\gamma^2-1}}
\right]^2.
\label{eq:population_dispersion}
\end{equation}

Here $\sigma_B$ and $\sigma_\gamma$ denote the standard
deviations of the magnetic-field strength and the parallel
Lorentz factor about their fiducial values, respectively.
The quantity $\sigma_E$ is the resulting standard deviation
of the emitted photon energy in the local source frame,
evaluated along the magnetic-field direction ($\theta=0$). For $\sigma_B/B=\sigma_\gamma/\gamma=0.1$ at the fiducial
point, the estimated relative dispersion is approximately
$11.5$ per cent.

These results identify a kinematic regime in which photons
emitted close to the field direction can remain concentrated
in energy. The emergent line profile additionally depends
on the angular transition probability, the electron and
magnetic-field distributions, and radiative transfer.
The kinematic energy concentration alone therefore does not
determine the feature's strength or detectability.

\section{Recoil and resonant reabsorption}
\label{sec:recoil}

The same transitions that produce the emitted photons also
populate the ground Landau level with recoiling electrons.
Their parallel momenta determine the photon energies measured
in their rest frames and, consequently, whether subsequent
resonant absorption can occur. We first derive this recoil
population from the emission kinematics of
Section~\ref{sec:kinematics}.

\subsection{The final electron population}
\label{sec:final_electrons}

Using the recoil relations of Section~\ref{sec:kinematics} and writing
$\mu=\cos\theta_\ast$, the final ground-state electron has
Lorentz factor $\gamma_{f,\ast}=a-\epsilon_\ast$, and dimensionless
parallel momentum $u_{f,\ast}\equiv p_{\parallel,f,\ast}/(m_e c)=-\epsilon_\ast\mu$.
These satisfy $\gamma_{f,\ast}^2-u_{f,\ast}^2=1$.
Their transformation to the local source frame gives

\begin{equation}
\begin{aligned}
\gamma_f &= \gamma(\gamma_{f,\ast}+\beta u_{f,\ast}),\\
u_f &= \gamma(u_{f,\ast}+\beta\gamma_{f,\ast}),
\end{aligned}
\end{equation}

where $u_f=p_{\parallel,f}/(m_e c)$ and
$\beta_f=u_f/\gamma_f$ is the signed parallel velocity
in units of $c$. For forward emission ($\mu=1$),
$\gamma_{f,\ast}=(1+b)/a$ and $u_{f,\ast}=-b/a$.
Defining $D_f\equiv\gamma_f+u_f=\gamma_f(1+\beta_f)$,
the Doppler factor along the positive field direction,
we obtain

\begin{equation}
\begin{aligned}
D_f&=\frac{D}{a},\\
\gamma_f&=\frac{1}{2}\left(\frac{D}{a}+\frac{a}{D}\right),\qquad
u_f=\frac{1}{2}\left(\frac{D}{a}-\frac{a}{D}\right).
\end{aligned}
\end{equation}

For forward emission, the final electron moves along the
positive field direction when $D>a$ and in the opposite
direction when $D<a$. At $D=a$, it is at rest in the local
source frame. This is also the condition that cancels
the quadratic angular dependence of the photon energy
in Section~\ref{sec:angular_dispersion}. For $B=10^{15}$~G and $\gamma=4$, forward emission gives
$\gamma_f\simeq1.01$ and $\beta_f\simeq0.145$.

The initial electron distribution and the angular
transition probability determine the statistical weights
of the resulting recoil momenta. Electrons with small
$|\beta_f|$ can remain in the emitting region for long
times, motivating the finite-time treatment of their
accumulation and escape below.

\subsection{The condition for resonant reabsorption}
\label{sec:resonant_reabsorption}

Consider an emitted photon encountering a ground-state
electron with parallel velocity $\beta_f c$ in the local
source frame. Primes denote quantities measured in the
rest frame of this absorbing electron before the
interaction. The photon energy $E'$ and propagation
angle $\theta'$, measured relative to the magnetic field
in that frame, are related to their local source-frame
values by
\begin{equation}
\begin{aligned}
E' &= \gamma_f E(1-\beta_f\cos\theta),\\
\cos\theta' &=\frac{\cos\theta-\beta_f}{1-\beta_f\cos\theta}.
\end{aligned}
\label{eq:photon_absorber_frame}
\end{equation}

A boost along the magnetic field leaves its strength
unchanged. Applying the absorption resonance condition
derived in equation~\eqref{eq:absorption_energy} to the rest frame of the
encountered electron, with $\vartheta=\theta'$, gives
$E'=E_{\rm res}(\theta')$, or explicitly,

\begin{equation}
E'=m_ec^2\,\frac{2b}{1+\sqrt{1+2b\sin^2\theta'}}.
\label{eq:reabsorption_condition}
\end{equation}
This condition must be evaluated using the field and electron
velocity at the interaction point.

For a photon propagating along the positive magnetic-field
direction in the local source frame ($\theta=0$),
equation~\eqref{eq:photon_absorber_frame} gives $\theta'=0$: the photon also propagates
along the field in the absorbing electron's rest frame. Using
$D_f=\gamma_f(1+\beta_f)$ and $\gamma_f(1-\beta_f)=D_f^{-1}$, its energy in the absorbing electron's rest frame is
$E'=E/D_f$.

Now consider a forward photon produced by the transition
discussed in Section~\ref{sec:final_electrons}. Its local
energy is $E_0=m_ec^2Db/a$, and the corresponding recoil
electron has $D_f=D/a$. A different ground-state electron
with this same parallel momentum, encountered at the same
magnetic-field strength, measures
\begin{equation}
E'=\frac{E_0}{D_f}=\frac{m_ec^2Db/a}{D/a}=b m_ec^2.
\label{eq:matched_recoil_resonance}
\end{equation}

This equals the axial resonance energy from equation~\eqref{eq:reabsorption_condition}.
Within the adopted kinematic approximations, a forward
photon can therefore resonantly interact with another
ground-state electron having the corresponding recoil
momentum, provided that the magnetic-field strength is
the same at emission and interaction. This does not
require a second encounter with its parent electron. For the
fiducial parameters, a photon with local energy
$E_0\simeq13.4\,{\rm MeV}$ is measured at
$E'\simeq11.6\,{\rm MeV}$ by a matching electron with
$\gamma_f\simeq1.01$.

Resonance alone does not establish a large optical depth.
The interaction probability depends on the column density
of matching electrons, the polarization-dependent cross
section and its finite width, and the spatial evolution
of the magnetic field and particle distribution.
For a photon of fixed local energy $E$ propagating along
the positive magnetic-field direction, the electron
Doppler factor and dimensionless parallel momentum
required for resonance at a given location satisfy
\begin{equation}
\begin{aligned}
D_{f,{\rm res}}&=\frac{E}{b m_ec^2},\\
u_{f,{\rm res}}&=\frac{1}{2}
\left(D_{f,{\rm res}}-D_{f,{\rm res}}^{-1}\right).
\end{aligned}
\label{eq:resonant_electron_momentum}
\end{equation}

Here the subscript ``res'' denotes electron quantities
evaluated at resonance: $D_{f,\rm res}$ and $u_{f,\rm res}$
are the Doppler factor and dimensionless parallel momentum
required for an electron to resonantly absorb a forward
photon of local energy $E$ at the specified magnetic field. A finite resonance width selects a neighborhood of this
momentum. The population available within that neighborhood,
including the accumulation of slowly moving electrons,
must therefore be determined before evaluating the direct
transmission of the emitted photons.

\subsection{Electron accumulation and direct photon transmission}
\label{sec:finite_slab}

To evaluate the accumulation of recoil electrons, we
represent the emitting region as a plane-parallel slab
occupying $0\leq x\leq H$, with cross-sectional area $A_s$
and a uniform magnetic field along the $x$-direction.
The recoil-electron population is initially absent.
Ground-state electrons are supplied at a spatially
uniform, time-independent rate from $t=0$ to
$t=T_{\rm inj}$ and escape through either boundary. Their subsequent motion is ballistic: forces, collisions, and radiative feedback on the prescribed electron population are neglected.

Let $v=\beta_f c$ denote the signed parallel velocity
and $q_v(v)$ the electron production rate per unit volume
and per unit velocity, both specified in the local source
frame. The total injection rate is
$\dot N_{\rm inj}=A_sH\int_{-c}^{c}q_v(v)\,dv$.
To specify this source term, let $p_{\rm dec}(\gamma)$ be the
normalized distribution of initial parallel Lorentz factors
among decay events, with $\int_1^\infty p_{\rm dec}(\gamma)\,d\gamma=1$.
Let $\zeta=\pm1$ label the initial electron spin states and
$w_\zeta$ their fractions of decay events, with
$\sum_\zeta w_\zeta=1$. These are event weights, not the
instantaneous abundances of excited electrons.

For the Sokolov--Ternov prescription, the fundamental angular
law in the frame with zero initial parallel momentum, summed over
photon polarizations and integrated over azimuth, follows from
equations~(1), (2), and (7) of \citet{2005ApJ...630..430B}.
Writing $\mu=\cos\theta_\ast$, its normalized probability per
unit $\mu$ is
\begin{equation}
\begin{aligned}
\xi(\mu;b)&=\frac{\sqrt{1+2b\mu^2}}{a},\\
G(\mu;b)&=\frac{a^2-\xi^{-1}}{a^2(1+\xi)^2}
 \exp\!\left[-\frac{1-\xi}{1+\xi}\right],\\
P_\zeta(\mu;b)&=\frac{G(\mu;b)}
 {\displaystyle\int_{-1}^{1}G(\tilde\mu;b)\,d\tilde\mu}.
\end{aligned}
\label{eq:normalized_angular_probability}
\end{equation}

The electron ground state has $\zeta_f=-1$. The fundamental
decay from $\zeta_i=-1$ thus conserves spin, while the decay
from $\zeta_i=+1$ flips it. In the frame of zero initial
parallel momentum, the respective total rates are
$\Gamma_{-,\ast}=(1+a^{-1})\overline{\Gamma}_{\ast}$ and
$\Gamma_{+,\ast}=(1-a^{-1})\overline{\Gamma}_{\ast}$,
where $\overline{\Gamma}_{\ast}$ is the spin-averaged rate
\citep{2005ApJ...630..430B}. Their ratio is
\begin{equation}
\frac{\Gamma_{+,\ast}}{\Gamma_{-,\ast}}
=\frac{a-1}{a+1}\longrightarrow 1
\qquad (b\gg1).
\label{eq:spin_decay_ratio}
\end{equation}
At $B=10^{15}$~G, the spin-flip rate is 0.744 times the
spin-conserving rate. The factor $(1-\zeta/a)$ cancels when
each angular distribution is normalized separately, so both
channels have the same polarization-summed angular probability
$P_\zeta$ in equation~\eqref{eq:normalized_angular_probability}.
The probability per unit solid angle is $P_\zeta/(2\pi)$.

The recoil mapping of Section~\ref{sec:final_electrons} gives
\begin{equation}
\begin{aligned}
v_f(\gamma,\mu)&=c\,
\frac{\beta(a-\epsilon_\ast)-\epsilon_\ast\mu}
     {a-\epsilon_\ast-\beta\epsilon_\ast\mu},\\
\epsilon_\ast&=\frac{2b}{a+\sqrt{1+2b\mu^2}},
\end{aligned}
\label{eq:recoil_velocity_mapping}
\end{equation}
where $\beta=\sqrt{1-\gamma^{-2}}$. The injection distribution is
therefore
\begin{equation}
\begin{aligned}
q_v(v)&=\frac{\dot N_{\rm inj}}{A_sH}
\sum_{\zeta=\pm1}w_\zeta
\int_1^\infty d\gamma\,p_{\rm dec}(\gamma)\\
&\quad\times\int_{-1}^{1}d\mu\,P_\zeta(\mu;b)
\delta_{\rm D}\!\left[v-v_f(\gamma,\mu)\right],
\end{aligned}
\label{eq:recoil_injection_distribution}
\end{equation}
where $\delta_{\rm D}$ is the Dirac delta distribution.
Integrating over $v$ recovers $\dot N_{\rm inj}/(A_sH)$.
The angular integral uses starred-frame probabilities; the
boost enters through $v_f$.  The rate $\dot N_{\rm inj}$ is defined per unit local source-frame time, and $p_{\rm dec}$ is the normalized
Lorentz-factor distribution of those decay events. No additional lifetime weighting is therefore required.

While injection is active, the number density per unit
velocity, $f_v(x,v,t)$, obeys
\begin{equation}
\frac{\partial f_v}{\partial t}
+
v\frac{\partial f_v}{\partial x}
=
q_v(v),
\label{eq:ballistic_transport}
\end{equation}
with zero initial density and no incoming particles at
the boundaries. The solution along characteristics is
\begin{equation}
\begin{gathered}
f_v(x,v,t)=q_v(v)\min\left[t,t_{\rm up}(x,v)\right],\\
0\leq t\leq T_{\rm inj}\,.
\end{gathered}
\label{eq:slab_distribution}
\end{equation}

Here $t_{\rm up}(x,v)$ is the travel time from the
upstream boundary to position $x$, obtained by tracing
the particle trajectory backward:
$t_{\rm up}=x/v$ for $v>0$,
$t_{\rm up}=(H-x)/|v|$ for $v<0$, and
$t_{\rm up}=\infty$ for $v=0$.
Thus, electrons with $v=0$ accumulate as
$f_v(x,0,t)=q_v(0)t$ during injection.

At an elapsed time $0\leq T\leq T_{\rm inj}$, we define
the spatially averaged number density per unit velocity
as $\bar f_v(v,T)\equiv H^{-1}\int_0^H f_v(x,v,T)\,dx$.
We write $\bar f_v(v,T)=q_v(v)t_{\rm eff}(v,T)$, where
$t_{\rm eff}$ is the effective accumulation time,
accounting for escape through the slab boundaries.
Averaging equation~(\ref{eq:slab_distribution}) over the slab gives

\begin{equation}
t_{\rm eff}(v,T)=
\begin{cases}
T-\dfrac{|v|T^2}{2H}, & |v|T<H,\\[6pt]
\dfrac{H}{2|v|}, & |v|T\geq H.
\end{cases}
\label{eq:effective_residence_time}
\end{equation}
For slow electrons, $t_{\rm eff}\rightarrow T$ as
$v\rightarrow0$. A finite injection age therefore avoids
the divergent accumulation obtained by extending a
steady-state escape prescription to zero velocity.
The phase after injection terminates is not evaluated here.

For the opacity calculation, we use the density per unit
parallel momentum, $f_p(x,p_\parallel,t)$, defined by
$f_p\,{\rm d}p_\parallel=f_v\,{\rm d}v$.
Since ground-state electrons satisfy
$p_\parallel=m_e\gamma_f v$, the conversion is
$f_p(x,p_\parallel,t)=f_v(x,v,t)/(m_e\gamma_f^3)$.

Consider a photon emitted at $(x_0,t_0)$ and propagating
along the field toward $x=H$. Its local energy $E$ remains
constant in the adopted uniform slab. The optical depth
for removal from the direct component is

\begin{equation}
\begin{aligned}
\tau(E,x_0,t_0)&=\int_{x_0}^{H}\mathrm{d}x
\int_{-\infty}^{\infty}\mathrm{d}p_\parallel\\
&\quad\times f_p\left(x,p_\parallel,t_0+\frac{x-x_0}{c}\right)\\
&\quad\times(1-\beta_f)\,
\sigma_{\rm abs}\left[\gamma_f(1-\beta_f)E;B\right].
\end{aligned}
\label{eq:slab_optical_depth}
\end{equation}
Here $\sigma_{\rm abs}$ is the adopted resonant removal
cross section in the electron rest frame, with the
polarization prescription understood. The factor
$(1-\beta_f)$ accounts for the relative photon--electron
flux. The electron density is evaluated at the time
the photon reaches each position, rather than at a
single snapshot.

Applying the active-injection solution throughout the photon
trajectory requires $t_0+(H-x_0)/c\leq T_{\rm inj}$. For emission at a specified position $x_0$, the direct
spectral contribution is
\begin{equation}
F_{\rm dir}(E,x_0,t_0)
=
F_{\rm em}(E,x_0,t_0)
\exp[-\tau(E,x_0,t_0)].
\label{eq:F_dir}
\end{equation}

This component counts photons that escape without a
resonant interaction. Photons absorbed and reemitted,
or scattered into other directions or energies, require
a separate transfer calculation and are not treated
as physically destroyed.

The direct rays considered here remain exactly parallel to the
uniform magnetic field. In the vacuum propagation approximation,
their transverse energy is zero, below the threshold for
one-photon magnetic pair creation, and the magnetic
photon-splitting rate vanishes in this limit. These statements
do not extend to oblique or redistributed photons, or to
propagation through a curved magnetosphere. The reported
fractions therefore quantify local direct transmission under
the prescribed particle distributions; predicting the total
escaping line additionally requires radiative transfer and
the evolution of the surrounding plasma.

\subsection{Resonant cross section}
\label{sec:resonance_profile}

To calculate removal from the direct photon component,
we adopt an isolated-resonance profile for propagation
along the magnetic field. In the absorbing electron's
rest frame, the axial resonance energy is
$E_B\equiv E_{\rm res}(0)=b m_e c^2$.
For axial electron de-excitation, the emitted amplitudes obey
$M_{\mathrm X}=iM_{\mathrm O}$ in a transverse linear basis
obtained as the axial limit of the O and X modes. The emitted
state is therefore $(\mathrm O+i\mathrm X)/\sqrt{2}$ for either
initial spin; equal spin-event weights do not depolarize it.
The sign convention for helicity is immaterial provided it is
used consistently in emission and scattering. A parallel boost
preserves this selection.

In axial ground-state scattering, the two incident-linear
contributions of the Sokolov--Ternov expression are denoted
$\sigma_{(1)}$ and $\sigma_{(2)}$, for the resonant and crossed
diagrams, respectively \citep{2014PhRvD..90d3014G}. Coherently
combining the incident amplitudes gives
$\sigma_{e^-}^{\rm em}=2\sigma_{(1)}$ for the emitted helicity
and $\sigma_{e^-}^{\rm opp}=2\sigma_{(2)}$ for the opposite one;
the linear-state result is $\sigma_{(1)}+\sigma_{(2)}$.
Thus the emitted-state isolated-pole strength is twice the
linear-state strength. This factor does not apply to the
whole nonresonant cross section.

We represent the emitted-helicity isolated pole as the sum of
two Lorentzian components:

\begin{equation}
\sigma_{\rm abs}(E';B)=
\sum_{s=1}^{2}
\frac{S_s}{\pi}
\frac{\Delta_s/2}
{(E'-E_B)^2+(\Delta_s/2)^2}\,.
\label{eq:cross_sect}
\end{equation}

Here $s=1,2$ labels the two intermediate spin
contributions in the adopted prescription, $S_s$ is
the integrated strength of each component, and
$\Delta_s$ is its full width at half maximum in
the incident photon energy $E'$.

Each Lorentzian is normalized over the full detuning
axis. For $\Delta_s\ll E_B$, the positive-energy integral
satisfies $\int_0^\infty \sigma_{\rm abs}(E';B)\,dE'
\simeq S$, where $S\equiv S_1+S_2$.
The integrated strength $S$ has dimensions of cross
section times energy and is distinct from the peak
cross section.

For the transport calculations, we adopt the axial
isolated-resonance normalization

\begin{equation}
\begin{aligned}
S_{\rm fid}&=4\pi^2\alpha_{\rm f}\bar{\lambda}_{C}^{\,2}m_ec^2\\
&\simeq3.52\times10^{-28}\ {\rm cm^2\,erg}\,.
\end{aligned}
\end{equation}
Here $\alpha_f$ is the fine-structure constant and
$\bar\lambda_C=\hbar/(m_e c)$ is the reduced electron
Compton wavelength. We assign
$S_1=S_{\rm fid}(1-a^{-1})/2$ and
$S_2=S_{\rm fid}(1+a^{-1})/2$, so that
$S_1+S_2=S_{\rm fid}$. At $B=10^{15}$~G, the fractional strengths are
$S_1/S_{\rm fid}\simeq0.427$ and
$S_2/S_{\rm fid}\simeq0.573$.

The direct photons retain their emitted helicity. Scattered
photons are removed from this component; their polarization
redistribution is not followed.

The conversion between the level width and the incident-photon
width requires accounting for the motion of the intermediate
electron.  Let $\Gamma_{E,s}$ denote the full width at half maximum
of the intermediate excited Landau level in its
zero-parallel-momentum frame. In the absorbing
electron's rest frame, the intermediate-state energy is
$\mathcal{E}_1(E')=\sqrt{a^2m_e^2c^4+E'^2}$, and the energy
mismatch is $\mathcal{R}(E')=m_e c^2+E'-\mathcal{E}_1(E')$.
At $E'=E_B$, the intermediate electron has Lorentz factor
$(1+b)/a$, while
$\left.{\rm d}\mathcal{R}/{\rm d}E'\right|_{E_B}=1/(1+b)$.
Time dilation reduces the level width in this frame to
$a\Gamma_{E,s}/(1+b)$. Linearizing the energy mismatch around
the resonance therefore gives

\begin{equation}
\Delta_s\simeq a\Gamma_{E,s}.
\end{equation}
This relation applies to the isolated pole and distinguishes
the level energy width from the width measured by varying
the incident photon energy.

For the numerical prescription at $B=10^{15}\ {\rm G}$,
component 1 is paired with
$\Gamma_{E,1}\simeq6.24\ {\rm keV}$ and component 2 with
$\Gamma_{E,2}\simeq8.38\ {\rm keV}$.   The corresponding incident-photon widths are approximately $42.4$ and $57.1\, {\rm keV}$. The component pairing is part of the
specified kernel and must be retained when reproducing
the calculations. The underlying spin-dependent decay
and resonant scattering formalisms are discussed by
\cite{2005ApJ...630..430B} and \cite{2014PhRvD..90d3014G}.

The Lorentzian profile is a local approximation near
the fundamental resonance. Its extension into the
wings is a modelling prescription rather than a
calculation of the nonresonant magnetic Compton cross
section. The resulting transmission fractions therefore
describe direct propagation under the adopted kernel;
numerical convergence alone does not establish its
accuracy far from resonance. This limitation is
particularly relevant to the cold-target calculations.

We check this prescription against the axial, ground-state
scattering expressions of \citet{2014PhRvD..90d3014G} in
Appendix~\ref{app:kernel_benchmark}. Isolating the fundamental
pole in their nondispersive Sokolov--Ternov formulation
reproduces the adopted total strength, its spin partition,
and the two incident-photon widths. The formal cross section
away from the pole differs from the Lorentzian wings.
Replacing only the cold-target term by its full-angle integral,
while retaining the archived recoil opacity and emitted spectrum,
changes the 7--22~MeV fraction from 0.882 to 0.880.
This is a controlled comparison within that formalism:
some outgoing directions exceed the pair-creation thresholds,
so it does not establish a complete physical opacity.

\section{Emission spectrum and direct transmission}
\label{sec:local_results}

We apply the slab prescription of Section~\ref{sec:finite_slab} to an illustrative configuration with magnetic-field strength $B=10^{15}$~G,
slab thickness $H=1$~km, cross-sectional area $A_s=1.38\times10^9\,{\rm cm^2}$, and photon emission at the slab midpoint, $x_0=H/2$.  The total production rate of ground-state recoil electrons is
$\dot{N}_{\rm inj}=10^{36}\,{\rm s^{-1}}$. Injection remains active throughout photon propagation.

For the prescribed decay events, the initial parallel Lorentz
factors follow a lognormal distribution, with mean
$\langle\gamma\rangle=4$ and relative standard deviation
$\sigma_\gamma/\langle\gamma\rangle=0.1$. Only the physical
domain $\gamma\geq1$ is retained. We denote the normalized
distribution by $p_\gamma(\gamma)$ and set
$p_{\rm dec}=p_\gamma$ in
equation~\eqref{eq:recoil_injection_distribution}. The magnetic field
is fixed, so the field dispersion considered in
Section~\ref{sec:angular_dispersion} is not included in
this example.

For this reference calculation, we assume equal numbers
of decays from the two initial spin states,
$w_{+}=w_{-}=1/2$, with the angular probabilities normalized
as in equation~\eqref{eq:normalized_angular_probability}.
This specifies the weighting of decay events, rather
than an equilibrium spin population.

For photons emitted along the positive magnetic-field
direction, we write $E=KD$, where $K=m_e c^2 b/a$.
The corresponding initial parallel Lorentz factor is
$\gamma(E)=(E/K+K/E)/2$. At fixed $B$, the
starred-frame angular probability at $\theta_\ast=0$ is a
constant with respect to the parallel boost. Aberration
introduces the solid-angle Jacobian
$\mathrm{d}\Omega_\ast/\mathrm{d}\Omega=D^2$ on axis.
The photon-number spectrum per decay and per unit
solid angle in the local source frame therefore
has the shape

\begin{equation}
F_{\rm em}(E)\propto
p_\gamma[\gamma(E)]D^2
\left|\frac{d\gamma}{dE}\right|.
\label{eq:emitted_spectral_shape}
\end{equation}

Here $F_{\rm em}(E)$ denotes the energy dependence
of the unattenuated spectral contribution at the
specified emission position and time, $D=E/K$ and $d\gamma/dE=(1-D^{-2})/(2K)$. This expression describes the distribution of photon energies from prescribed decays. A luminosity spectrum would additionally require the excitation rate, source
geometry, and temporal emission prescription.

We calculate the direct component using
equations~\eqref{eq:slab_optical_depth}
and~\eqref{eq:F_dir}, with the resonance kernel specified in Section~\ref{sec:resonance_profile}.
Natural broadening of the emitted photons is neglected
in the present profile; the finite width of the absorption
resonance is retained in the transport calculation.

For comparison with the numerical results, we define
the direct photon fraction over the interval
$E_{\min}=7\,{\rm MeV}$ to $E_{\max}=22\,{\rm MeV}$ as

\begin{equation}
f_{\rm dir}(t_0)=
\frac{\displaystyle\int_{E_{\min}}^{E_{\max}}
F_{\rm dir}(E,H/2,t_0)\,dE}
{\displaystyle\int_{E_{\min}}^{E_{\max}}
F_{\rm em}(E,H/2,t_0)\,dE}.
\label{eq:direct_photon_fraction}
\end{equation}

The unattenuated spectrum has the time-independent
shape derived above; its common normalization cancels
in this ratio. The mean energy and standard deviation are evaluated
over the same interval, normalizing each spectrum by
its own photon number.

For this reference configuration, we obtain
$f_{\rm dir}\simeq0.962$ at an emission time $t_0=1\,{\rm ms}$. The relative dispersion of the transmitted component is
$\sigma_E/\langle E\rangle\simeq0.103$, indicating
little change in the spectral concentration for this
configuration. The detailed photon fractions and
spectral moments are listed in
Table~\ref{tab:local_transmission}.

This example illustrates a low-interaction regime of
the prescribed slab model. Its transmission depends
on the electron production rate, injection age, photon
birth position, geometry, and adopted resonance kernel.
The quoted fraction applies to the direct component
within the specified energy interval; it does not
establish the total escaping luminosity or the
detectability of a line against a continuum.

The relativistic reference, with an axial photon energy of
13.4~MeV for $\gamma=4$, is retained as an example of feature
formation and local transmission. The Galactic source estimate
in Section~\ref{sec:galactic_benchmark} instead adopts
$\gamma=1$ and $E_0\simeq1.70$~MeV; its luminosity is
calculated separately, without rescaling the present
7--22~MeV transmission fractions.

\begin{table}[!tb]
\renewcommand{\arraystretch}{1.2}\setlength{\tabcolsep}{4pt}
\centering
\caption{Local direct-component transmission for axial photons
emitted at the slab midpoint in the recoil-only
reference configuration. Photon fractions and moments are integrated over 7--22 MeV; the unattenuated profile is normalized to unity over this interval. Injection remains active during photon propagation. Here $t_0$ is the elapsed local time between the onset of
electron injection and photon emission.
The opacity uses the emitted circular helicity. Moments are
normalized to each spectrum separately and displayed to three
significant figures; full-precision values are retained in the
numerical records.}
\label{tab:local_transmission}
\begin{tabular}{lrrr}
\toprule
\makecell{Injection age\\($t_0$)} & \makecell{Direct\\fraction} & \makecell{Mean\\(MeV)} & \makecell{Standard deviation\\(MeV)}\\
\midrule
Unattenuated & 1.00 & 13.7 & 1.41\\
$1\ \mu$s & 0.996 & 13.7 & 1.41\\
$10\ \mu$s & 0.979 & 13.7 & 1.41\\
$100\ \mu$s & 0.966 & 13.7 & 1.42\\
$1$ ms & 0.962 & 13.7 & 1.41\\
\bottomrule
\end{tabular}

\end{table}

\section{Physical interpretation and limitations}
\label{sec:Physical_interpretation}

We now discuss the physical requirements and limitations
of the emission and transmission model. We examine the
excitation and energy supply, the sensitivity of direct
transmission to the target population, and the distinction
between local transmission and source viability.

\subsection{Excitation and energy supply}
\label{sec:excitation}

The calculation in Section~\ref{sec:local_results} assumes a prescribed
population of excited electrons. We now examine the
associated energy requirements and an illustrative
collisional mechanism that can supply this population.

Assuming that each excitation is followed by an
$n=1\rightarrow0$ decay within the emitting region,
the excitation and recoil-electron injection rates
satisfy $\dot N_{\rm exc}=\dot N_{\rm inj}$. For newly supplied electrons in the first excited level,
the total particle energy injection rate is
$\dot{\mathcal{E}}_{\rm inj}
=\dot N_{\rm inj}\langle\gamma a\rangle m_ec^2$.  At fixed $B=10^{15}\,{\rm G}$ and
$\langle\gamma\rangle=4$, the mean initial energy is
approximately $13.9\,{\rm MeV}$ per electron.

The illustrative rate
$\dot{N}_{\rm inj}=10^{36}\,{\rm s^{-1}}$
therefore corresponds to
$\dot{\mathcal{E}}_{\rm inj}\simeq
2.2\times10^{31}\,{\rm erg\,s^{-1}}$.
This quantity includes electron rest energy and is an
injection accounting scale, rather than the escaping
line luminosity. If pre-existing particles are repeatedly
excited, the required power must instead be calculated
from their energy gain during each excitation cycle.

Magnetic pair creation provides a possible connection
between energetic radiation and excited particles,
but direct recycling of the fundamental decay photons
is subject to a kinematic restriction.

Under a boost along the magnetic field, the transverse
photon momentum is invariant, $E\sin\theta=E_\ast\sin\theta_\ast$. 
Equation~\eqref{eq:decay_energy} consequently implies

\begin{equation}
E\sin\theta\leq(a-1)m_ec^2.
\label{eq:decay_transverse_bound}
\end{equation}

For one-photon magnetic pair creation, let $n_+$ and
$n_-$ denote the Landau levels of the produced positron
and electron, respectively. The kinematic threshold is $E\sin\theta
\geq m_ec^2 \left[\sqrt{1+2n_+b}+\sqrt{1+2n_-b}
\right]$.  This threshold is a necessary condition; the conversion
rate also depends on photon polarization and the
allowed channels.  The lowest threshold involving an excited particle,
$(n_+,n_-)=(0,1)$ or $(1,0)$, is
$(1+a)m_ec^2$. It exceeds the upper bound in
equation~\eqref{eq:decay_transverse_bound}.
A fundamental decay photon therefore cannot directly
replenish the first excited level through this pair
channel at the same magnetic-field strength and
propagation angle.

This restriction does not exclude pair creation into
two ground-state particles when its threshold and
polarization conditions are satisfied. Such a process,
however, does not directly supply an excited Landau
population. Changes in propagation angle or magnetic
field, additional energetic photons, and transitions
from higher levels require separate treatment.
Magnetar cascade calculations provide relevant context
for these processes
\citep{2025ApJ...991..178H}.

An illustrative excitation channel is Coulomb scattering
of ground-state electrons by ions.  We denote the cross section for excitation from $n=0$ to $n=1$
by $\sigma_{01}$ and adopt Eq.~(21) of Ref.~\cite{2007arXiv0706.3578L}.  In the approximation of a stationary ion with negligible
recoil energy, conservation of electron energy gives
$\gamma_{\rm in}=a\gamma$.
Here $\gamma_{\rm in}$ is the Lorentz factor of the incident
ground-state electron, while $\gamma$ describes the parallel
motion after excitation to $n=1$. At $B=10^{15}$ G,
$a\simeq6.81$, so incident electrons with
$\gamma_{\rm in}\simeq20.4$--$27.2$ can supply excited
electrons with $\gamma\simeq3$--$4$.

Evaluation of the excitation cross section, summed over
final spin states and both signs of the final parallel
momentum, gives
$\sigma_{01}/Z^2\simeq(4.94$--$6.05)\times10^{-26}$~cm$^2$
over this interval, where $Ze$ is the ion charge.
Within this approximation, the fraction of excitations
that reverse the electron's parallel momentum is below
$1.1\times10^{-5}$. The excited particles therefore
predominantly retain the direction of the incident beam.

For an ion column density $\mathcal{N}_i$, the probability
of a first excitation is
$P_{01}(\gamma_{\rm in})
=1-\exp[-\mathcal{N}_i\sigma_{01}(\gamma_{\rm in})]$,
when competing interactions and changes in the incident
energy before excitation are neglected. If
$p_{\rm in}(\gamma_{\rm in})$ is the normalized distribution
of the incident particle flux, the excitation rate is

\begin{equation}
\dot{N}_{\rm exc}
=\dot{N}_{\rm beam}
\int_a^\infty
p_{\rm in}(\gamma_{\rm in})
P_{01}(\gamma_{\rm in})\,{\rm d}\gamma_{\rm in}.
\end{equation}

Here $\dot N_{\rm beam}$ is the total incident electron
rate and $\dot N_{\rm exc}$ is the excitation rate.
The lower integration limit, $\gamma_{\rm in}=a$,
is the excitation threshold.  In the thin-target limit,
$\mathcal{N}_i\sigma_{01}\ll1$, the normalized
distribution of excited particles is

\begin{equation}
p_{\rm exc}(\gamma)
=
\frac{
a\,p_{\rm in}(a\gamma)\sigma_{01}(a\gamma)
}{
\displaystyle
\int_1^\infty
a\,p_{\rm in}(a\widetilde{\gamma})
\sigma_{01}(a\widetilde{\gamma})
\,{\rm d}\widetilde{\gamma}
}.
\end{equation}

The factor $a=d\gamma_{\rm in}/d\gamma$ is the
Jacobian of the energy mapping, while $\sigma_{01}$
weights the incident distribution by the excitation
probability.  For the illustrative hydrogen target with
$\mathcal{N}_i=10^{23}$~cm$^{-2}$, we adopt an incident
lognormal distribution with mean Lorentz factor 27.2
and relative standard deviation 0.1. The mean excitation
probability is approximately $6.0\times10^{-3}$ in the
thin-target approximation. Producing
$\dot N_{\rm exc}=10^{36}$~s$^{-1}$ therefore requires
$\dot N_{\rm beam}\simeq1.7\times10^{38}$~s$^{-1}$.
The corresponding incident kinetic power is
$L_{\rm beam}=\dot N_{\rm beam}
\langle\gamma_{\rm in}-1\rangle m_e c^2
\simeq3.6\times10^{33}$~erg~s$^{-1}$.

This construction connects the prescribed decay rate
to an explicit excitation process and incident energy
supply. The beam distribution and target conditions
remain prescribed; their dynamical and thermal
evolution must be evaluated separately. The corresponding
transmission example and its temperature sensitivity
are discussed in Section~\ref{sec:transmission_scope}.

\subsection{Transmission sensitivity and model limitations}
\label{sec:transmission_scope}

We examine how direct transmission depends on the
electron injection rate and the presence of a cold
or longitudinally thermal target. These tests retain
the prescribed slab geometry and resonance kernel,
and quantify the sensitivity of the local transmission
rather than escape through an entire magnetosphere.

At fixed geometry, injection history, and normalized
particle distribution, the adopted equations imply
$f_p\propto\dot N_{\rm inj}$ and
$\tau_{\rm rec}\propto\dot N_{\rm inj}$. Increasing the particle supply to obtain a larger photon
production rate therefore also increases the resonant
opacity within this prescription. The low-opacity
example cannot be extrapolated to a luminous source
without recalculating its transmission and checking
the validity of the prescribed-background approximation.

The dependence on the injection rate can be evaluated without
approximating the energy-dependent opacity by a single
effective optical depth. Defining
$\eta=\dot{N}_{\rm inj}/\dot{N}_0$, with
$\dot{N}_0=10^{36}\,{\rm s}^{-1}$, the direct photon fraction is
\begin{equation}
f_{\rm dir}(\eta,t_0)=
\frac{
\int_{E_{\min}}^{E_{\max}}
F_{\rm em}(E)
\exp[-\eta\,\tau_0(E,t_0)]\,{\rm d}E
}{
\int_{E_{\min}}^{E_{\max}}
F_{\rm em}(E)\,{\rm d}E
}\,.
\end{equation}

Here $\tau_0(E,t_0)\equiv
\tau_{\rm rec}(E,H/2,t_0;\dot N_0)$ is the recoil-electron
optical depth for the reference configuration of
Section~\ref{sec:local_results}. The scaling assumes fixed geometry,
injection history, normalized particle distribution,
and resonance kernel.

At $t_0=1\,{\rm ms}$, the direct fractions are approximately
$0.962$, $0.696$, $0.0617$, and $0.00440$ for
$\eta=1$, $10$, $100$, and $1000$, respectively.
A direct fraction of $0.5$ is reached at
$\dot{N}_{\rm inj}\simeq2.0\times10^{37}\,{\rm s}^{-1}$.
Thus, the high transmission of the reference example is
restricted to a low-injection regime. Increasing the
excitation rate to obtain a brighter source simultaneously
increases the resonant opacity in this prescribed slab.

For the fully ionized hydrogen target, the electron
column equals the proton column,
$N_t=\mathcal{N}_i=10^{23}$~cm$^{-2}$. The incident electron beam has
a lognormal Lorentz-factor distribution with mean 27.2
and relative standard deviation 0.1. The excited-electron
distribution is weighted by the total Coulomb excitation
cross section for $n=0\rightarrow1$, as specified in
Section~\ref{sec:excitation}. Since each excitation is followed
by a fundamental decay, this case uses $p_{\rm dec}=p_{\rm exc}$
in equation~\eqref{eq:recoil_injection_distribution}.
In the thin-target approximation, the production of $10^{36}$
excited electrons per second is treated as spatially uniform.

For this extension, we retain the equal weighting of decay
events from the two initial spin states adopted in Section~\ref{sec:local_results},
normalizing each spin-dependent angular distribution separately.
The total Coulomb excitation cross section determines the
energy weighting of the excited-electron population, while
the relative spin-event weights remain prescribed. Thus,
the calculation does not infer spin-resolved excitation
populations from the collisional process.

Unlike the midpoint-emission example of Section \ref{sec:local_results},
this calculation averages the direct transmission over
photon production depths throughout the slab. Including
resonant attenuation by the prescribed cold target
electrons and the corresponding recoil population gives
a depth-averaged direct photon fraction of approximately
0.88 at $t_0=1\ {\rm ms}$ in the local 7--22 MeV band.
The comparison with the recoil-only value of 0.962
therefore involves changes in the excitation weighting
and photon birth positions, as well as the addition
of target electrons; it does not isolate the effect
of target opacity alone. Both results use the resonance
prescription of Section \ref{sec:resonance_profile}.

We describe the target electrons by a one-dimensional
relativistic thermal distribution with zero bulk velocity
in the slab frame. Defining
$u=p_\parallel/(m_e c)$,
$\gamma_u=\sqrt{1+u^2}$,
$\beta_u=u/\gamma_u$, and
$\Theta_\parallel=k_{\rm B}T_\parallel/(m_e c^2)$,
the probability density per unit $u$ is
\begin{equation}
f_T(u)=
\frac{\exp[-(\gamma_u-1)/\Theta_\parallel]}
{\displaystyle\int_{-\infty}^{\infty}
\exp[-(\sqrt{1+\tilde u^2}-1)/\Theta_\parallel]
\,d\tilde u}.
\end{equation}

Here $T_\parallel$ is the longitudinal electron
temperature and $k_B$ is the Boltzmann constant. The effective removal cross section for photons propagating
along the positive field direction is
\begin{equation}
 \overline{\sigma}_T(E;B)=
 \int_{-\infty}^{\infty}
 f_T(u)(1-\beta_u)\,
 \sigma_{\rm abs}\!\left[E(\gamma_u-u);B\right]
 \,{\rm d}u,
 \label{eq:thermal_removal_cross_section}
\end{equation}
where $\sigma_{\rm abs}$ is the resonance kernel specified
in Section~\ref{sec:resonance_profile}. The argument $E(\gamma_u-u)$ is the photon
energy in the target-electron rest frame, and $(1-\beta_u)$
accounts for the relative photon--electron flux.

For a uniform target of total electron column $N_t$,
the target optical depth from a photon birth position $x_0$
to the slab boundary is
$\tau_T(E,x_0)=N_t(1-x_0/H)\overline{\sigma}_T(E;B)$.
For spatially uniform photon production with the same
emitted spectral shape at every depth, the depth-averaged
transmission is

\begin{equation}
\begin{aligned}
\mathcal{T}(E,t_0)&=\frac{1}{H}\int_0^H dx_0\\
&\quad\times\exp\left[-\tau_{\rm rec}(E,x_0,t_0)
-\tau_T(E,x_0)\right],
\end{aligned}
\label{eq:thermal_depth_transmission}
\end{equation}

where $\tau_{\rm rec}$ is the recoil-electron optical depth
evaluated along the photon trajectory using the prescription
of Section~\ref{sec:finite_slab}. The directly transmitted spectrum is
$F_{\rm dir}(E,t_0)=F_{\rm em}(E,t_0)\mathcal{T}(E,t_0)$. Here $F_{\rm em}(E,t_0)$ and $F_{\rm dir}(E,t_0)$
denote spectra integrated over the photon production
depths. The cold-target calculation is recovered as
$\Theta_\parallel\rightarrow0$, for which
$\overline{\sigma}_T(E;B)\rightarrow\sigma_{\rm abs}(E;B)$.

We tested the sensitivity of the direct component to a
finite longitudinal temperature of the target electrons,
while keeping the excitation source and recoil population
fixed. For the reference configuration, the direct photon
fraction in the local 7--22 MeV band decreases from
approximately 0.88 in the cold-target limit to 0.74, 0.60,
and 0.45 at $k_{\rm B}T_\parallel=1$, 3, and 10 keV,
respectively. Thus, substantial direct transmission
persists across the prescribed temperature range within
the adopted absorption model.

\begin{figure*}[!t]
\centering
\includegraphics[width=0.65\textwidth]{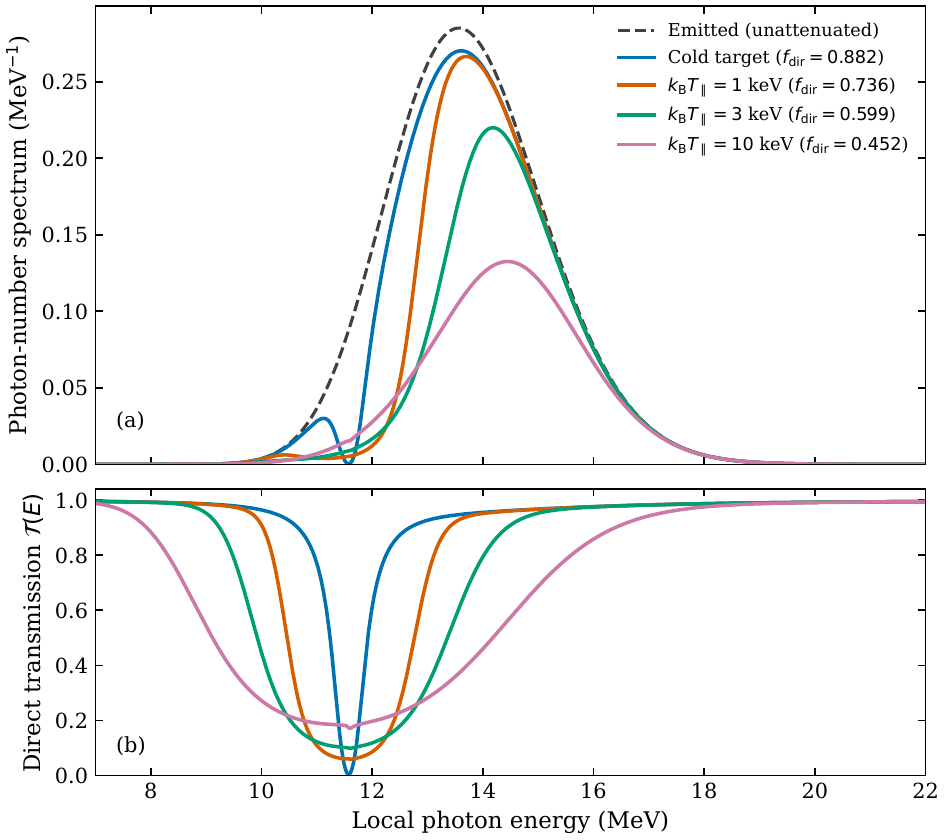}
\caption{Local direct transmission for the collision-weighted excitation example at $t_0=1$~ms. (a) Emitted and directly transmitted photon-number spectra for a cold target and longitudinal temperatures $k_{\rm B}T_\parallel=1$, 3, and 10~keV. Only the emitted spectrum is normalized to unit integral over 7--22~MeV; transmitted curves retain the same normalization, so their integrals equal the direct fractions given in the legend. (b) Energy-dependent transmission, averaged over uniformly distributed photon birth positions. The calculation uses $B=10^{15}$~G, $H=1$~km, $A_s=1.38\times10^9$~cm$^2$, $\dot N_{\rm exc}=10^{36}$~s$^{-1}$, and target column $N_t=10^{23}$~cm$^{-2}$. The excitation source and recoil population remain fixed in the thermal tests. Curves use the emitted-helicity isolated-resonance prescription, including its off-resonance continuation, and represent the conditional local transmission summarized in Table~\ref{tab:transmission_summary}. The additional scattering channel with the final electron in $n=1$, considered in panel~B of Table~\ref{tab:transmission_summary}, is not included.}
\label{fig:thermal_transmission}
\end{figure*}

Figure~\ref{fig:thermal_transmission} shows the corresponding
directly transmitted spectra and energy-dependent transmission.
The cold target produces a localized attenuation feature near
the stationary-electron resonance, whereas longitudinal thermal
motion broadens the affected energy interval. All transmitted
spectra retain the normalization of the emitted spectrum, so
their integrated areas directly give the reported photon
fractions. The figure therefore displays both the reduction
in direct transmission and the accompanying spectral
distortion, which cannot be inferred from the integrated
fractions alone.

These temperatures are sensitivity parameters rather
than predictions of the thermal evolution.   For an initially much colder target containing $N_e=N_tA_s=1.38\times10^{32}$ electrons, the nonrelativistic longitudinal thermal energy is
$U_\parallel\simeq N_e k_B T_\parallel/2$.
Remaining below $k_B T_\parallel=1$~keV over 1~ms
therefore requires an average net heating power into
longitudinal electron motion below approximately
$1.1\times10^{26}$~erg~s$^{-1}$.
This condition provides a quantitative target for
calculations of energy deposition, electron--ion
exchange, and cooling.

Table~\ref{tab:transmission_summary} summarizes the transmission
calculations under a common normalization. At fixed excitation
weighting and photon birth-position distribution, adding the
cold target reduces the direct fraction from 0.968 to 0.882.
The thermal tests and the restricted-band scattering diagnostic
are listed separately.

To quantify the effect of an additional scattering channel,
we calculate the cross section $\sigma_{n=1}(E)$ leaving
the target electron in the first excited Landau level,
using the amplitudes in equations~(A1) and (A2) of
\citet{2000ApJ...540..907G}, with their cross-section normalization.
The target electrons are initially at rest in the ground
state, and the incident photons propagate parallel to the
magnetic field. We sum over both final electron spin states
and photon polarizations and integrate over the outgoing
directions. The initial ground state has a single allowed
spin. The incident amplitudes are combined coherently for
the emitted circular state before taking their squared modulus;
equality of the linear-state cross sections does not justify
a scalar average. We use the zero-width
expression outside its resonance pole, restricting the
diagnostic to the local $12.2$--$18\,{\rm MeV}$ band.
At the adopted field, the threshold for this final state is
$b m_e c^2\simeq11.6$~MeV; the next excited final level
has threshold $2b m_e c^2\simeq23.2$~MeV and is inaccessible
in this band. The first scattered photon satisfies
$E_{\rm sc}\leq E-bm_ec^2<7$~MeV throughout the selected
interval and therefore leaves the initial $7$--$22$~MeV band.

For the prescribed cold target with
$N_t=10^{23}\,{\rm cm^{-2}}$, the additional optical depth
and the resulting depth-averaged transmission are

\begin{equation}
\begin{aligned}
\tau_{n=1}(E,x_0)&=N_t(1-x_0/H)\sigma_{n=1}(E),\\
\mathcal{T}_{n=1}(E,t_0)&=\frac{1}{H}\int_0^H dx_0\\
&\quad\times\exp\!\bigl[-\tau_{\rm base}(E,x_0,t_0)\\
&\hspace{4.8em}-\tau_{n=1}(E,x_0)\bigr],
\end{aligned}
\label{eq:n1_depth_transmission}
\end{equation}
where $\tau_{\rm base}$ is the sum of the recoil and
cold-target optical depths in
equation~\eqref{eq:thermal_depth_transmission}.
We integrate $F_{\rm em}\mathcal{T}_{n=1}$ over
$12.2$--$18$~MeV and divide by the initial photon number
in $7$--$22$~MeV. The same denominator is used for the
control without this channel; neither spectrum is
renormalized after the energy cut.

An independent implementation of the scattering calculation,
applied to the archived emission spectrum and base optical-depth
arrays, with their isolated-pole opacities evaluated for the
emitted helicity, gives retained fractions of $0.817$ without
the additional channel and $0.796$ with it
(Table~\ref{tab:transmission_summary}, panel~B).
This corresponds to a decrease of approximately 2.08 percentage
points, or 2.54 per cent relative to the control. Independent amplitude and reduced-coefficient evaluations
agree. Angular refinement and energy-interpolation checks on
the fixed archived base change the fraction with the additional
channel by less than $1.1\times10^{-10}$ in absolute value. This check establishes
numerical stability for the prescribed base, not its physical
uncertainty or the accuracy of its original generation.

The additional loss is modest within this diagnostic.
A self-consistent total-opacity calculation must combine
the resonant and nonresonant contributions consistently and
include photon redistribution and secondary emission from
the excited target electrons. These processes are not included
in the removal calculation. The imposed spectral cut also
prevents this test from establishing preservation of the
full line profile.

Finally, the spectral concentration calculated here
refers to the emitted photon component. Its contrast
against a continuum and equivalent width have not been
determined. Sections~\ref{sec:galactic_benchmark}
and~\ref{sec:observational_scaling} introduce a separate
Galactic luminosity benchmark and illustrative photon counts;
they do not apply an instrumental response to these reference spectra.
\begin{table*}[t]
\renewcommand{\arraystretch}{1.15}
\centering
\caption{Depth-averaged direct photon transmission for the
collision-weighted excitation example. All fractions are
normalized to the photons initially emitted in the local
7--22~MeV band and evaluated at $t_0=1$~ms.}
\label{tab:transmission_summary}
\small

\begin{ruledtabular}
\begin{tabular}{lr}
Configuration & Fraction \\
\hline
\multicolumn{2}{l}{
\textit{A. Direct transmission in 7--22~MeV}} \\
\hline
Recoil electrons only & 0.968 \\
Recoil electrons + cold target & 0.882 \\
Recoil electrons + target at
$k_{\rm B}T_\parallel=1$~keV & 0.736 \\
Recoil electrons + target at
$k_{\rm B}T_\parallel=3$~keV & 0.599 \\
Recoil electrons + target at
$k_{\rm B}T_\parallel=10$~keV & 0.452 \\
\hline
\multicolumn{2}{l}{
\textit{B. Photons retained in 12.2--18~MeV}} \\
\hline
Recoil electrons + cold target & 0.817 \\
Same configuration + additional scattering & 0.796 \\
\quad with final electron state $n=1$ & \\
\end{tabular}
\end{ruledtabular}

\medskip
\begin{minipage}{\textwidth}
\footnotesize
All cases use the collision-weighted excitation distribution
and uniformly distributed photon birth positions, with the
reference parameters specified in
Section~\ref{sec:transmission_scope}.
The thermal tests retain the prescribed emitting and recoil
electron populations.
In panel~B, photons outside 12.2--18~MeV are discarded without
renormalizing the initial photon population; the additional
scattering contribution acts on the initially stationary
cold-target electrons and is treated as a removal term within
that interval. Both entries use the same archived base spectrum
and recoil arrays, with the isolated-pole optical depths
converted to the emitted circular helicity.
The independent calculation of the additional channel is
described in Section~\ref{sec:transmission_scope} and
equation~\eqref{eq:n1_depth_transmission}.
These results quantify transmission within the prescribed
local model with the emitted circular polarization.
\end{minipage}
\end{table*}

\subsection{Energy and escape requirements for a newborn-magnetar source}
\label{sec:source_requirements}

A newly born millisecond magnetar can in principle provide
a magnetorotational energy reservoir for an excitation rate
larger than that adopted in the reference calculation.
We do not model the dissipation mechanism here. The following
relations separate the energy and particle supply from the
transfer problem. All powers, photon energies, and particle
rates in this subsection are defined in the same local source
frame, using its time coordinate. Let $L_{\rm line,em}$ and
$L_{\rm line,esc}$ denote the true luminosities in emitted
transition photons and in the escaping line component,
respectively, integrated over directions. Define the
energy escape fraction as
$f_{\rm esc}^{(E)}=L_{\rm line,esc}/L_{\rm line,em}$.
Its evaluation requires specifying the line component and
including all relevant transfer processes, including photons
redistributed into that component.

The direct fractions in Tables~\ref{tab:local_transmission}
and~\ref{tab:transmission_summary} instead count photons:
$f_{\rm dir}^{(N)}\equiv f_{\rm dir}$, as defined in
equation~\eqref{eq:direct_photon_fraction}.
For the same emission positions, directions, times, and
local energy interval, the directly transmitted energy fraction is
\begin{equation}
f_{\rm dir}^{(E)}=
\frac{\displaystyle\int_{E_{\min}}^{E_{\max}}
E F_{\rm dir}(E)\,dE}
{\displaystyle\int_{E_{\min}}^{E_{\max}}
E F_{\rm em}(E)\,dE},
\label{eq:direct_energy_fraction}
\end{equation}
where $F_{\rm em}$ and $F_{\rm dir}$ are photon-number spectra
and their other arguments are suppressed. The two direct
fractions need not coincide when transmission depends on energy.
Moreover, neither is generally the global $f_{\rm esc}^{(E)}$:
the slab results concern a selected direction and band and
exclude photons that undergo an interaction before escaping.

Let $L_{\rm diss}$ be the locally dissipated power and
$\eta_{\rm exc}=L_{\rm line,em}/L_{\rm diss}$ the fraction
converted into transition photons before transfer.
Define the angular beaming factor by
$\mathcal{B}=L_{\rm iso}^{\rm loc}/L_{\rm line,esc}$, where
$L_{\rm iso}^{\rm loc}$ is the isotropic-equivalent escaping
line luminosity along the selected direction, evaluated in
the local source frame. Energy conservation then gives
\begin{equation}
 \frac{L_{\rm iso}^{\rm loc}}{\mathcal{B}}
 =L_{\rm line,esc}
 =f_{\rm esc}^{(E)}\,\eta_{\rm exc}L_{\rm diss}.
 \label{eq:energy_condition}
\end{equation}
An isotropic-equivalent luminosity inferred from observations
must be related to $L_{\rm iso}^{\rm loc}$ using the source
geometry and the transformations of photon energy, direction,
and arrival time; it is not inserted directly into this local
balance. The angular factor $\mathcal{B}$ does not by itself
account for gravitational or bulk-motion energy and time shifts.

For one fundamental photon per excitation, the rate is
$\dot N_{\rm exc}=L_{\rm line,em}/\langle E\rangle_{\rm em}$.
In terms of the escaping luminosity, this becomes
$\dot N_{\rm exc}=L_{\rm iso}^{\rm loc}/(\mathcal{B}f_{\rm esc}^{(E)}\langle E\rangle_{\rm em})$. Here $\langle E\rangle_{\rm em}$ is the photon-number-weighted mean local energy over all emitted fundamental photons and directions. This mean is distinct from the axial energy $E_0$ and from the directional, band-limited moments in Table~\ref{tab:local_transmission}.

A useful particle-supply constraint follows by comparing this
rate with a magnetospheric particle flux. We use the near-star
Goldreich--Julian density estimate $n_{\rm GJ}\simeq
|\boldsymbol{\Omega}\cdot\mathbf{B}|/(2\pi ec)$ \citep{1969ApJ...157..869G}, where $\boldsymbol{\Omega}$ is the stellar angular-velocity vector. Let $\kappa n_{\rm GJ}$ denote the number density of particles available for excitation.   If each particle undergoes $N_{\rm cyc}$ effective excitation
cycles and the supply streams at approximately $c$ along
the magnetic field through the full slab cross-sectional
area $A_s$, then
\begin{equation}
 \dot N_{\rm exc}
 \lesssim
 \kappa N_{\rm cyc}n_{\rm GJ}cA_{\rm s}.
 \label{eq:particle_supply_condition}
\end{equation}
The particle flux and excitation rate must be expressed in the same frame. This relation constrains the product $\kappa N_{\rm cyc}$ under the adopted supply prescription, without specifying a detailed acceleration or pair-creation model. 

For the direct component, define the effective energy-weighted
optical depth as
$\tau_{\rm eff}^{(E)}\equiv-\ln f_{\rm dir}^{(E)}$.
This definition uses the spectrally averaged transmission in
equation~\eqref{eq:direct_energy_fraction}; it is not an
arithmetic average of the energy-dependent optical depth.
The criterion $\tau_{\rm eff}^{(E)}\lesssim1$ characterizes
efficient direct transmission,
$f_{\rm dir}^{(E)}\gtrsim e^{-1}$.
It is not a necessary condition for every observable line,
and does not identify the direct fraction with the total
energy escape fraction in a transfer calculation that includes
redistribution.

Since the recoil column scales approximately as
$\dot N_{\rm exc}t_{\rm eff}/A_{\rm s}$, maintaining efficient
direct transmission as the excitation rate increases can
require particle removal, spatial expansion, or separation of
recoil electrons from the photon escape path. The deposited
energy must also remain compatible with the assumed target
temperature. For a newborn magnetar, the line-forming region
must be connected to an escape channel through the surrounding
magnetosphere or outflow; the slab is not a global model of
that environment.   Equations~\eqref{eq:energy_condition}
and~\eqref{eq:particle_supply_condition} express energy and
particle-supply constraints, while the effective optical
depth $\tau_{\rm eff}^{(E)}$ characterizes direct transmission.

\subsection{A favourable Galactic magnetar benchmark}
\label{sec:galactic_benchmark}

We now adopt $B=10^{15}$~G, $\gamma=1$,
$A_s=6.5\times10^{11}$~cm$^2$, $H=50$~m, and
$\dot N_{\rm exc}=10^{44}$~s$^{-1}$, with a prescribed cold
target column $N_t=10^{23}$~cm$^{-2}$. Emission is uniform
throughout the layer, with equal numbers of decay events from
the two initial spin states. Luminosities are averaged over
$T=1$~s, with injection remaining active during the final
photon crossing, $H/c=1.67\times10^{-7}$~s. These parameters
define a separate benchmark; they do not replace the
$\gamma\simeq4$, 1-km reference calculations above.
All quantities in this subsection are local, and the
axial transition energy at the level centre is $E_0=1.70$~MeV.
We retain the emitted circular polarization and compare a
monochromatic control with a natural-width profile that
correlates photon energy and recoil.

Writing $P(\mu;b)=\sum_\zeta w_\zeta P_\zeta(\mu;b)$ for the
normalized angular law in equation~\eqref{eq:normalized_angular_probability},
the monochromatic emitted axial isotropic-equivalent luminosity is
$L_{\rm iso,em}^{\rm loc}=2\dot N_{\rm exc}P(1;b)E_0
=2.26\times10^{38}$~erg~s$^{-1}$.
For a normalized axial photon-number profile $\phi(E)$, define
$dL_{\rm iso,em}^{\rm loc}/dE=2\dot N_{\rm exc}P(1;b)E\phi(E)$.
The energy-averaged direct luminosity follows by integrating
the recoil, cold-target, and primary-pair columns along each
photon path, including its flight time:
\begin{equation}
\begin{aligned}
\overline L_{\rm iso,dir}^{\rm loc}
&=\frac{1}{TH}\int dE\,\frac{dL_{\rm iso,em}^{\rm loc}}{dE}
\int_0^T dt_0\int_0^H dx_0\\
&\quad\times\exp\bigl[-\tau_{\rm rec}(E,x_0,t_0)-\tau_t(E,x_0)\\
&\hspace{6.3em}-\tau_\pm(E,x_0,t_0)\bigr].
\end{aligned}
\label{eq:galactic_direct_luminosity}
\end{equation}
Here $\tau_{\rm rec}$, $\tau_t$, and $\tau_\pm$ are the
optical depths due to recoil electrons, cold-target electrons,
and primary-pair leptons, respectively. The monochromatic limit
has $\phi(E)=\delta(E-E_0)$. We use the axial, final-$n=0$
Sokolov--Ternov expression of \citet{2014PhRvD..90d3014G},
selecting $2\sigma_{(1)}$ for electrons and $2\sigma_{(2)}$
for positrons at the emitted helicity. Equal electron and
positron distributions consequently recover the linear-state
opacity per pair lepton. This selection replaces the scalar
average, while retaining the stated finite-width kernel.  The O and X modes have electric-field vectors parallel
and perpendicular, respectively, to the plane containing
the photon propagation direction and the magnetic field.  The outgoing X-mode contribution is integrated over all
allowed angles, while the O-mode contribution is restricted
to transverse photon energies below $2m_ec^2$.
The X-mode pair threshold $(1+a)m_ec^2$ is not reached.
This is a partial opacity: the resulting direct luminosity
is an upper bound when adding nonnegative removal terms
with the emission profile, populations, and retained kernel fixed.
It is not a prediction from a complete inclusive transfer calculation.
The treatment and numerical checks are specified in
Appendix~\ref{app:galactic_benchmark}.

Off-axis O-mode transition photons above the ground-state pair threshold are approximated as converting locally and promptly into electron--positron pairs, using the polarization-dependent conversion rates of \citet{2019MNRAS.486.3327H}. Integrating the emitted O-mode angular distribution above this threshold yields 0.428 pairs per excitation, or
$\dot N_\pm=4.28\times10^{43}$ pairs~s$^{-1}$,
for the adopted spin mixture.  We propagate both charges with their
birth velocities using the finite-age ballistic solution
in equation~\eqref{eq:slab_distribution}, with no net
annihilation sink or secondary cascade source. At 1~s the
volume-averaged density of pair leptons is
$\langle n_{e^-}+n_{e^+}\rangle=1.08\times10^{22}$~cm$^{-3}$,
corresponding to a number-weighted residence time of
$4.10\times10^{-7}$~s. This pair birth distribution is held
fixed in the natural-width comparison, while its opacity is
reevaluated at each photon energy.

The circular monochromatic calculation gives
$1.80\times10^{37}$ and $1.78\times10^{37}\ {\rm erg\,s^{-1}}$
without and with primary pairs, respectively. Incorporating
the joint photon--recoil natural-width profile gives
$2.01\times10^{37}$ and $1.97\times10^{37}\ {\rm erg\,s^{-1}}$.
The latter is about 11 per cent above the monochromatic value;
natural broadening preserves the luminosity scale but is not
negligible at percent accuracy. Appendix~\ref{app:galactic_benchmark}
specifies the profile and its wing-cut sensitivity. We therefore
adopt approximately $2.0\times10^{37}\ {\rm erg\,s^{-1}}$ as
the favourable local scale. The approximately 2 per cent
reduction from primary pairs in this profile calculation is small because
the surviving direct component is already dominated by
short paths near the boundary. The full-layer pair optical
depth at $E_0$, approximately 1.93 at 1~s, therefore cannot be applied
as a foreground screen to the entire source. Exactly axial
photons undergo neither magnetic one-photon pair creation
nor photon splitting in the adopted straight, uniform-field
vacuum. Thus the calculation identifies a favourable local
luminosity scale of order $10^{37}$~erg~s$^{-1}$, conditional
on ballistic removal and the stated opacity prescription.

For ground-state electrons initially at rest, the minimum power
needed to prepare the assumed $n=1$ states at zero parallel momentum
is $P_{\rm exc,min}=\dot N_{\rm exc}(a-1)m_ec^2
\simeq4.75\times10^{38}\ {\rm erg\,s^{-1}}$.
This energy ledger does not credit recovery of recoil kinetic
energy in subsequent excitation cycles; the minimum refers to
this specified preparation prescription. It is distinct from
both the isotropic-equivalent luminosity
and the power of the particular Coulomb beam in
Section~\ref{sec:excitation}. For a newborn magnetar with
spin period $P_\ast=1$~ms, polar dipole field $B_p=10^{15}$~G,
radius $R_\ast=10$~km, and moment of inertia
$I_\ast=10^{45}$~g~cm$^2$, an orthogonal vacuum-dipole estimate
\citep{2001ApJ...552L..35Z} gives $L_{\rm sd,0}=B_p^2R_\ast^6\Omega_\ast^4/(6c^3)
\simeq9.6\times10^{48}\ {\rm erg\,s^{-1}}$.
The rotational energy is $E_{\rm rot}=I_\ast\Omega_\ast^2/2
\simeq2.0\times10^{52}\ {\rm erg}$, where $\Omega_\ast=2\pi/P_\ast$. The characteristic spin-down
time is approximately $2.0\times10^3$~s, much longer than
the 1-s emission interval. In this order-of-magnitude energy
ledger, let $\eta_{\rm feed}$ be the product of the fraction
of spin-down power delivered to the layer and the efficiency
of preparing the specified excited states. Under this supply
prescription, the required effective coupling is
$\eta_{\rm feed}\gtrsim P_{\rm exc,min}/L_{\rm sd,0}
\simeq4.9\times10^{-11}$.
This establishes an adequate energy reservoir under an
explicit coupling condition; it does not derive the
excitation efficiency or particle circulation. The millisecond
spin period is distinct from the 1-s duration and from
the electron parallel Lorentz factor $\gamma=1$.

\subsection{Photon-energy coverage and observational scaling}
\label{sec:observational_scaling}

The axial transition energy, $E_0=Dm_ec^2b/\sqrt{1+2b}$, provides a simple connection between the local magnetic field and instrumental energy coverage. For $\gamma=1$, a local field $B=10^{13}$~G gives
$E_0\simeq96$~keV, within the 15--150~keV imaging band of
Swift/BAT,\footnote{\url{https://swift.gsfc.nasa.gov/proposals/tech_appd/swiftta_v12/node25.html}}
whereas $B=10^{14}$~G gives approximately 492~keV.
The $B=10^{15}$~G benchmark gives 1.70~MeV, within the
approximately 0.2--40~MeV band of the Fermi/GBM BGO detectors
\citep{2009ApJ...702..791M}. Finally, $B=10^{16}$~G and
$\gamma=5$ give $E_0\simeq53.8$~MeV, in the energy range
addressed by the Fermi/LAT low-energy (LLE) analysis.\footnote{\url{https://fermi.gsfc.nasa.gov/ssc/data/analysis/LAT_caveats_p8r3v2.html}}
These are local kinematic examples, before gravitational
or cosmological energy shifts. Changing $B$ or $\gamma$
requires a new opacity and excitation estimate before
assigning the same escaping luminosity to another band.
The historical keV cyclotron-transfer studies discussed in
the Introduction provide a precedent for spectral structures
surviving resonant interactions, but do not supply the
luminosity or transfer efficiency of the present MeV model.

For a narrow feature received at energy $E_{\rm obs}$ from a Galactic source at distance $d$, let $F_{\rm line}$ be the received line energy flux averaged over the observer interval $\Delta t_{\rm obs}$, and define $L_{\rm iso}^{\rm obs}=4\pi d^2F_{\rm line}$.  This definition incorporates any propagation losses and energy/time shifts before detection. The expected source counts over an observer interval
$\Delta t_{\rm obs}$ are approximately
\begin{equation}
\begin{aligned}
N_{\rm det}&\simeq
\frac{L_{\rm iso}^{\rm obs}\,\Delta t_{\rm obs}}
{4\pi d^2E_{\rm obs}}\,A_{\rm eff}(E_{\rm obs},\vartheta_{\rm det})\\
&\simeq770\left(\frac{L_{\rm iso}^{\rm obs}}
{5\times10^{37}\ {\rm erg\,s^{-1}}}\right)
\left(\frac{A_{\rm eff}}{5\times10^3\ {\rm cm^2}}\right)\\
&\quad\times\left(\frac{\Delta t_{\rm obs}}{1\ {\rm s}}\right)
\left(\frac{E_{\rm obs}}{1.70\ {\rm MeV}}\right)^{-1}
\left(\frac{d}{1\ {\rm kpc}}\right)^{-2}.
\end{aligned}
\label{eq:galactic_counts}
\end{equation}
Here $A_{\rm eff}$ is the detector effective area at the
photon energy and incidence angle $\vartheta_{\rm det}$;
it is distinct from the emitting area $A_s$. The luminosity
normalization $5\times10^{37}$~erg~s$^{-1}$ is an optimistic
scaling choice, not the computed value in
Section~\ref{sec:galactic_benchmark}. Likewise,
$5\times10^3$~cm$^2$ is an illustrative effective area,
not a response assigned to BAT or GBM at 1.70~MeV;
geometrical detector areas cannot be substituted for
$A_{\rm eff}$. With these normalizations, the expected
counts are approximately 31 at 5~kpc and 8 at 10~kpc.
These numbers illustrate the Galactic distance scaling for the adopted luminosity and effective area; line-detection significance additionally depends on the background, continuum, and detector energy response.

Historical emission-line reports provide a useful comparison of
brightness scales. \citet{1981Natur.290..378M} reported features
predominantly at 400--460~keV and interpreted them as annihilation
radiation gravitationally shifted from 511~keV near neutron stars.
This interpretation uses $E_{\rm obs}=g_{\rm gr}(511~{\rm keV})$;
it does not require a cosmological redshift. Landau transitions
provide a different production mechanism whose photons experience
the same gravitational energy shift. For example, the 492-keV
local axial energy at $B=10^{14}$~G and $\gamma=1$ would be received
at 400--460~keV for $g_{\rm gr}\simeq0.81$--0.93. This is a
kinematic correspondence; the escaping luminosity at this lower
field has not been recalculated.

For Galactic emission along the field with $\gamma=1$ and no
additional bulk Doppler factor, the field corresponding to an
observed line energy follows by inverting
$E_{\rm obs}=g_{\rm gr}m_ec^2b/\sqrt{1+2b}$:
\begin{equation}
\begin{gathered}
B_{\rm L}=B_c\left[x^2+x\sqrt{1+x^2}\right],\\
x\equiv\frac{E_{\rm obs}}{g_{\rm gr}m_ec^2}.
\end{gathered}
\label{eq:historical_landau_field}
\end{equation}
The fields in Table~\ref{tab:historical_lines} use
$g_{\rm gr}=1$ as an explicit reference. Table~\ref{tab:historical_lines} lists five historical reports and the present comparison scales. The reported line fluence
$S_e$ is distinct from the full-burst fluence. Using the reported
mean line photon flux $F$ and centroid $\overline E$, we estimate
$\overline L_{\rm iso}^{\rm obs}\simeq4\pi d^2\overline E F$.
At an explicitly assumed $d=1$~kpc, the five reports correspond
to approximately $(1.1$--$9.4)\times10^{37}$~erg~s$^{-1}$.
These are conditional luminosities, not distance measurements
or identifications of those events as Galactic magnetars.

For a sustained observer-frame line luminosity, the received fluence is
$S_{\rm line}^{\rm obs} =L_{\rm iso}^{\rm obs}\Delta t_{\rm obs}/(4\pi d^2)$. Taking $L_{\rm iso}^{\rm obs}=2.0\times10^{37}\ {\rm erg\,s^{-1}}$, $\Delta t_{\rm obs}=10$~s, and $d=1$~kpc gives $S_{\rm line}^{\rm obs}\simeq 1.7\times10^{-6}\ {\rm erg\,cm^{-2}}$.  The resulting fluence is comparable to several values in
Table~\ref{tab:historical_lines}. The adopted observer luminosity
is a brightness normalization motivated by the local
$1.97\times10^{37}$~erg~s$^{-1}$ benchmark near 1.70~MeV;
identifying the two assumes favourable propagation and neglects
energy/time shifts and angular redistribution. Sustaining this
observer luminosity for 10~s gives a line isotropic-equivalent
energy of $2.0\times10^{38}$~erg. The 10-s interval is an
illustrative extension requiring sustained emission and escape
conditions, rather than a new time-dependent transfer result.
The comparison therefore establishes overlap in brightness
scales under explicit assumptions, without fitting the historical
features or assigning the computed 1.70-MeV luminosity to the
400--460-keV band.

\begin{table*}[!t]
\centering
\small
\renewcommand{\arraystretch}{1.2}
\setlength{\tabcolsep}{5pt}
\caption{Historical emission-line reports and Galactic comparison
estimates. Panel~A lists selected energies and line fluences from
\citet{1981Natur.290..378M}, with Landau fields for axial emission,
$\gamma=g_{\rm gr}=1$, and luminosities inferred assuming $d=1$~kpc.
Field bounds follow the reported energy bounds through
equation~\eqref{eq:historical_landau_field}. Panel~B gives the local
model's partial-opacity luminosity upper bound averaged over 1~s
[Section~\ref{sec:galactic_benchmark}]; panel~C gives the
illustrative observer-frame fluence scaling for 10~s
[Section~\ref{sec:observational_scaling}].}
\label{tab:historical_lines}
\begin{tabular}{lrrrr}
\toprule
Event or estimate & $E$ & $B_{\rm L}$ & $S_e$ & $L_{\rm iso}$\\
 & (keV) & ($10^{14}$~G) & ($10^{-6}$~erg~cm$^{-2}$) & ($10^{37}$~erg~s$^{-1}$)\\
\midrule
\multicolumn{5}{l}{\textit{A. Reported lines and conditional Landau fields and luminosities}}\\
18 September 1978 & $400\pm50$ & $0.71^{+0.15}_{-0.14}$ & $2.1\pm0.5$ & 3.3\\
4 November 1978 & $400\pm50$ & $0.71^{+0.15}_{-0.14}$ & $5.7\pm0.9$ & 9.4\\
16 January 1979 & $420\pm50$ & $0.77^{+0.16}_{-0.14}$ & $1.9\pm0.7$ & 1.5\\
18 April 1979 & $450\pm40$ & $0.86^{+0.13}_{-0.12}$ & $2.7\pm0.8$ & 2.2\\
22 June 1979 & $460\pm40$ & $0.89^{+0.13}_{-0.12}$ & $3.5\pm1.0$ & 1.1\\
\midrule
\multicolumn{5}{l}{\textit{B. Calculated local Galactic benchmark, $B=10^{15}$~G, $\gamma=1$}}\\
Direct component with primary pairs & $1.70\times10^3$ & 10.0 & --- & 1.97\\
\midrule
\multicolumn{5}{l}{\textit{C. Observer-frame scaling, $d=1$~kpc, $\Delta t_{\rm obs}=10$~s}}\\
Sustained line brightness & --- & --- & 1.7 & 2.0\\
\bottomrule
\end{tabular}

\medskip
\begin{minipage}{0.97\textwidth}
\footnotesize
Energies, fluences, and luminosities in panels~A and~C
are observer-frame quantities. In panel~B, the photon
energy and axial direct isotropic-equivalent luminosity
are local, and the field entry is the adopted $B$. The quoted
energy is the profile centre; the luminosity includes the
correlated natural-width treatment and emitted circular helicity.
\end{minipage}

\end{table*}

\subsection{Direct-escape limits in high-luminosity bursts:
application to GRB~221009A}
\label{sec:application_grb221009a}

The relevant luminosity for the production--escape balance is
that of the transition photons, not the bolometric luminosity
of a GRB. At fixed geometry, injection history, and normalized
particle distribution, their production and the recoil opacity
both increase with $\dot N_{\rm exc}$
(Section~\ref{sec:transmission_scope}). An emitting region can
therefore generate photons at the required energy while strongly
attenuating their direct component. This defines an unfavourable
high-luminosity regime for the specified configuration, rather
than a universal luminosity threshold for GRBs.

For the relativistic reference of Section~\ref{sec:local_results},
define the axial isotropic-equivalent luminosity before transfer
by $L_{\rm iso,em}^{\rm loc}=C_{\rm ax}\dot N_{\rm exc}$. With
$K=m_ec^2b/a$, $P(1;b)$ from
equation~\eqref{eq:normalized_angular_probability}, and averages
over the reference decay distribution,
\begin{equation}
\begin{aligned}
C_{\rm ax}&=2K P(1;b)\langle D^3\rangle\\
&\simeq1.14\times10^{-3}\ {\rm erg}.
\end{aligned}
\label{eq:relativistic_luminosity_conversion}
\end{equation}
Here $C_{\rm ax}$ is the axial isotropic-equivalent energy
per excitation. The corresponding local production luminosity,
$L_{\rm iso,em}^{\rm loc}$, is distinct from both the true
angle-integrated power and the transmitted luminosity.
For $B=10^{15}$~G, $A_s=1.38\times10^9$~cm$^2$, $H=1$~km,
and $t_0=1$~ms, the narrow-resonance estimate for a 13.4-MeV
photon emitted at $x_0=H/2$ gives
$\tau_{\rm rec}\simeq0.0382
\bigl[\dot N_{\rm exc}/(10^{36}\,{\rm s^{-1}})\bigr]$.
The resonant particles cross the layer in approximately
$2.3\times10^{-5}$~s, permitting the steady ballistic estimate
for this velocity sector at the stated emission time.  Thus, unit recoil optical depth corresponds to $\dot N_{\tau=1}\simeq2.6\times10^{37}\ {\rm s^{-1}}$ and an axial isotropic-equivalent production luminosity
$L_{\tau=1}^{\rm loc}\equiv C_{\rm ax}\dot N_{\tau=1}
\simeq3.0\times10^{34}\ {\rm erg\,s^{-1}}$. This scale applies to the representative photon energy and birth depth; it is not a maximum transmitted luminosity or a band-averaged escape criterion.  In particular,
photons born near the boundary can still escape. The larger direct luminosity of the Galactic benchmark is compatible with this result because its area, thickness, and velocity distribution are different. Its transmission is evaluated separately.

GRB~221009A illustrates the high-luminosity difficulty. Its
reported MeV feature reaches an isotropic-equivalent luminosity
of order $10^{50}$~erg~s$^{-1}$, with a centroid evolving from
approximately 12 to 6~MeV in the Fermi/GBM analysis
\citep{2024Sci...385..452R}; a broader GECAM-C and Fermi/GBM
analysis reported evolution from approximately 37 to 6~MeV
\citep{2024SCPMA..6789511Z}. The local 9.9--13.4~MeV energies
obtained for $\gamma=3$--$4$ address the photon-energy scale,
but not the required escaping luminosity. A comparison with
the observed centroid uses
$E_{\rm obs}=\delta_{\rm bulk}g_{\rm gr}E/(1+z)$, with
$z=0.151$ \citep{2022GCN.32648....1D}; the luminosity also
requires consistent angular and time transformations.
Here $\delta_{\rm bulk}$ describes additional bulk motion,
distinct from the electron parallel Lorentz factor $\gamma$.
For illustration, setting
$L_{\rm iso,em}^{\rm loc}=10^{50}\ {\rm erg\,s^{-1}}$
for the reference angular distribution would require
$\dot N_{\rm exc}\simeq8.8\times10^{52}\ {\rm s^{-1}}$
even before attenuation. This rate greatly exceeds
the unit-optical-depth scale estimated above.
It is a conditional local comparison, not a conversion
of the observed luminosity into the source frame. Consequently, increasing the excitation rate alone does not
extend the transparent reference to the luminosity of this GRB.
GRB~221009A is an unfavourable case for that fixed-geometry
extension, whereas Section~\ref{sec:galactic_benchmark} supplies
a favourable local Galactic example. The restriction concerns
direct transmission in the prescribed source: the calculation
does not determine the line contribution of repeatedly scattered
photons or exclude a different geometry or relativistic outflow.

\section{Conclusions}
\label{sec:conclusions}

We have investigated the formation and local direct
transmission of MeV spectral features from fundamental
electron Landau transitions in a supercritical magnetic
field. The calculation connects relativistic emission
kinematics with the recoil population available for
subsequent resonant scattering.

The photon energy of a radiative de-excitation differs
from the absorption resonance of an initially stationary
ground-state electron.  At $B=10^{15}\,{\rm G}$, the fundamental transition produces axial photons of $1.70\,{\rm MeV}$ in the frame of zero initial parallel momentum. Parallel Lorentz factors
$\gamma=3$--$4$ raise this energy to approximately
$9.9$--$13.4\,{\rm MeV}$ in the local source frame. Near the field direction, compensation between the
intrinsic angular dependence and the Doppler shift can
reduce the angular variation of the emitted energy.

The same transitions produce ground-state recoil
electrons that can resonantly interact with the emitted
photons. For forward emission, another electron with
the matching recoil momentum measures the photon
exactly at the fundamental absorption resonance.
The availability and spatial distribution of these
electrons are therefore essential to the escape problem.
A finite-time injection treatment accounts for the
accumulation of slow particles without invoking a
divergent steady-state residence time.

In the illustrative uniform-field slab, the recoil-only
calculation for photons emitted at the slab midpoint
gives a directly transmitted fraction of approximately
96 per cent of the photons initially emitted in the
local 7--22 MeV band, at an emission time of 1 ms. A separate example, incorporating Coulomb
excitation, a prescribed cold hydrogen target, and
averaging over photon production depths, gives a direct
fraction of approximately 88 per cent. These values
characterize two specified configurations rather than
isolating the effect of target opacity. Both depend on
the adopted particle distributions and resonance kernel,
whose off-resonance continuation is particularly relevant
to the cold-target example. Adding scattering with the target
electron ending in $n=1$ reduces the retained $12.2$--$18$~MeV
fraction from 0.817 to 0.796, with both values normalized to
the initially emitted photons in $7$--$22$~MeV. An independent
implementation confirms this modest additional loss on the
archived base; the diagnostic does not establish the total opacity.

A separate Galactic benchmark with $\gamma=1$,
$A_s=6.5\times10^{11}$~cm$^2$, $H=50$~m, and a 1-s duration
gives a partial-opacity estimate of the axial direct
isotropic-equivalent luminosity of approximately
$2.0\times10^{37}$~erg~s$^{-1}$ near 1.70~MeV, using the
emitted circular helicity and a joint photon--recoil natural-width
profile. The profile increases the result by about 11 per cent
relative to the circular monochromatic control. Primary pairs
under ballistic escape reduce it by about 2 per cent.
For preparation from initially stationary ground-state electrons,
without crediting recoil-energy recovery, the minimum excitation power,
$4.75\times10^{38}$~erg~s$^{-1}$, requires an effective
coupling $\eta_{\rm feed}\gtrsim5\times10^{-11}$ to the
adopted millisecond-magnetar spin-down power.
This establishes energy-budget compatibility under
the stated coupling condition and identifies a favourable
local direct-escape regime. For the prescribed particle
populations, emission profile, and retained scattering kernel,
adding nonnegative removal terms can only reduce this
partial-opacity direct luminosity; a global magnetospheric
transfer calculation remains outside the present scope.

The production--escape balance also identifies an unfavourable
high-luminosity regime. For the relativistic reference, unit
recoil optical depth at 13.4~MeV for midpoint emission
corresponds to a local axial isotropic-equivalent production
luminosity of approximately
$3.0\times10^{34}$~erg~s$^{-1}$.
This configuration-dependent scale is not a maximum
transmitted luminosity. The larger direct luminosity of
the Galactic benchmark follows from its different geometry
and particle distribution. Increasing the excitation rate
at fixed geometry raises the recoil opacity, so efficient
direct transmission cannot be preserved by a simple
luminosity rescaling. GRB~221009A provides a specific
high-luminosity application: reproducing its photon-energy
scale alone is insufficient to account for the observed
line luminosity within this fixed-geometry extension.

The main result is a quantitative connection between MeV
photon production, recoil, excitation supply, and local escape,
illustrated by a favourable Galactic configuration and an
unfavourable high-luminosity extension. These statements concern
the prescribed local populations and the direct component.
Kinematic extensions place the transition in hard-X-ray or
LAT-LLE energy bands for other fields and parallel Lorentz
factors, while the count scaling in
equation~\eqref{eq:galactic_counts} makes the required
instrumental response and distance explicit.

\begin{acknowledgments}
NF acknowledges financial support from UNAM-DGAPA-PAPIIT through
grant IN112525.
\end{acknowledgments}

\section*{Data availability}
The archived numerical inputs, independent implementations, and
validation records supporting this work are available from the
corresponding author upon reasonable request. Archived inputs are
distinguished from independently reconstructed products, as described
in Appendix~\ref{app:reproducibility}.

\appendix
\section{Numerical reproducibility and absorption-profile checks}
\label{app:reproducibility}

\subsection{Numerical inputs and provenance}
\label{app:numerical_inputs}

Numerical values are displayed to two or three significant
figures; calculations retain their original precision.
Exact input settings and full-precision outputs are preserved
in the reproducibility records. Discrete numerical settings,
identifiers, and adopted integration bounds are not rounded.

The reproducibility package, available upon reasonable request,
separates the midpoint-emission
reference of Table~\ref{tab:local_transmission}, the archived
collisional base of Table~\ref{tab:transmission_summary} and
Fig.~\ref{fig:thermal_transmission}, and the independent scattering
diagnostics. The reference audit uses 256 angular and spatial
quadrature nodes, 25601 recoil-rapidity points, and 1201 photon
energies between 7 and 22~MeV. The archived electron-only optical depths used the linear-state
pole strength. For the emitted circular helicity, the products
reported here multiply those isolated-pole optical depths by two
before exponentiation, retaining the original spectra, grids,
and physical parameters. This is a change of polarization
prescription, not a regeneration of the archived inputs.

The archived collisional input contains the emitted spectrum,
recoil optical depths on a $1201\times64$ energy--depth grid,
64 Gauss--Legendre production-depth nodes and weights, and
the cold-target optical depth through the entire slab.
The remaining-path factor $(1-x_0/H)$ is applied to the latter
once, and transmission is averaged as $\langle e^{-\tau}\rangle$.
The original generator of these arrays is unavailable. An
independent reconstruction uses the equations in
Sections~\ref{sec:finite_slab}--\ref{sec:resonance_profile}
and~\ref{sec:excitation}; it does not read the archived arrays.
Its refined calculation uses 256 angular nodes, 204801 rapidity
points over $-2.7\leq y\leq5.3$, the same energy and depth grids,
and a separately converged thermal integration.

The reconstructed spectrum and recoil optical-depth matrix
are close to, but not identical to, the archived inputs.
For the cold and thermal full-band fractions, their absolute
differences are below $7.8\times10^{-5}$. Their historical
origin is undetermined. Table~\ref{tab:base_comparison} records
selected paired results; all entries in
Table~\ref{tab:transmission_summary} retain the archived base.
The independent $n=1$ diagnostic sums the final spins and
polarizations, using 512 outgoing-angle nodes and 465 energies
in 12.2--18~MeV. Its refinement tests interpolate each fixed
base separately and do not establish the accuracy of generating
that base. The package preserves parameters, commands,
dependencies, convergence records, and file hashes.

The final-$n=1$ amplitudes are evaluated in two independent
forms before integration. In reducing equations~(A1) and (A2)
of \citet{2000ApJ...540..907G}, the spin-flip coefficient
corresponding to $C_2$ has numerator
$2\omega+2\omega^2-\omega\omega^{\prime}(1+\mu)
-2\ell b+\omega^{\prime 2}(1-\mu^2)$, where $\ell=1$,
$\mu=\cos\theta^{\prime}$, and photon energies are in units
of $m_ec^2$. We use the $1+\mu$ dependence obtained directly
from these amplitudes. The incident circular superposition is
formed before summing over the final states. Angular orders
128, 256, and 512, adaptive angular integration, and refined
energy interpolation confirm the retained fraction to better
than $1.1\times10^{-10}$ in absolute value on the archived
base. Doubling the thermal momentum grid changes the full-band
fractions by less than $1.1\times10^{-8}$. These checks concern
numerical quadratures on fixed inputs, not physical uncertainty.

\begin{table*}[!t]
\centering
\caption{Comparison of the archived and independently reconstructed
collisional bases. Both columns use the initial 7--22~MeV photon
number as denominator. These are separate calculations with the
same physical parameters and emitted-helicity prescription;
the differences are not statistical errors.
Here $\Delta f=f_{\rm reconstructed}-f_{\rm archived}$ is
computed before rounding, so it resolves differences hidden
by the displayed fractions.}
\label{tab:base_comparison}
\begin{tabular}{lccc}
\hline
Configuration and retained band & Archived & Reconstructed & $\Delta f/(10^{-5})$\\
\hline
Cold target, 7--22~MeV & 0.882 & 0.882 & $-3.36$\\
Target at 1~keV, 7--22~MeV & 0.736 & 0.736 & $-7.02$\\
Cold target, 12.2--18~MeV & 0.817 & 0.817 & $-5.68$\\
Cold target plus final $n=1$, 12.2--18~MeV & 0.796 & 0.796 & $-5.72$\\
\hline
\end{tabular}
\end{table*}

\subsection{Absorption-profile benchmark}
\label{app:kernel_benchmark}

We implement equations~(39)--(44), (C15), and (C16) of
\citet{2014PhRvD..90d3014G} for initially stationary ground-state
electrons, photons parallel to $B$, and final electron level
$n=0$, summing outgoing photon polarizations. This is their
nondispersive, leading-order finite-width Sokolov--Ternov
expression, with the emitted-helicity selection
$2\sigma_{(1)}$ described in Section~\ref{sec:resonance_profile}.
Let $\sigma_{\rm ST}^{\rm form}$ denote its formal integral
over all outgoing angles, including angles
outside its stated pair-free domain. We distinguish this
integral from a complete physical cross section.

The dimensionless width integral gives $I_1(b)=0.589$.
The dimensionless rest-frame width and the incident-energy
widths are related by
\begin{equation}
\begin{aligned}
\Gamma_{\rm ave,\ast} &= \alpha_f b I_1(b)/a,\\
\Delta_\pm &= (1\mp a^{-1})a\Gamma_{\rm ave,\ast}m_ec^2.
\end{aligned}
\label{eq:benchmark_widths}
\end{equation}
The two incident-energy widths are 0.0424 and
0.0571~MeV. To compare integrated
strengths, we isolate the resonant diagram, freeze its
kinematic numerator at $E_B$, and integrate its Lorentzian factor over detuning and its angular coefficient over all
directions. The resulting pole strength agrees with
$S_{\rm fid}$ to $3\times10^{-10}$ relatively, with spin
fractions 0.427 and 0.573. This verifies the
normalization and pairing within the stated formalism;
it is not an integral of the entire nonresonant continuum.

Table~\ref{tab:kernel_comparison} quantifies differences in the
wings. We isolate their cold-target effect by replacing
$N_t\sigma_{\rm abs}(E)$ with
$N_t\sigma_{\rm ST}^{\rm form}(E)$ while leaving the
archived $F_{\rm em}$, $\tau_{\rm rec}$, geometry, and
normalization fixed. The full-band fraction becomes
0.880, compared with 0.882 for the prescribed
kernel: a decrease of 0.204 percentage points. The
12.2--18~MeV control similarly changes from 0.817 to
0.815. These tests do not replace either the recoil
kernel or the thermal calculations, and do not include
the additional final-$n=1$ channel of Table~\ref{tab:transmission_summary}B.

\begin{table}[!tb]
\centering
\caption{Formal ground-state scattering benchmark at
$B=10^{15}$~G. The ratio compares the full-angle integral
of the stated Sokolov--Ternov expression with the prescribed
Lorentzian kernel, both for the emitted circular helicity. It is not a correction factor certified
for a complete physical opacity.}
\label{tab:kernel_comparison}
\begin{tabular}{lc}
\hline
$E$ (MeV) & $\sigma_{\rm ST}^{\rm form}/\sigma_{\rm abs}$\\
\hline
7.0 & 0.680\\
10.0 & 0.902\\
$E_B\simeq11.6$ & 1.00\\
12.2 & 1.04\\
13.4 & 1.10\\
18.0 & 1.29\\
22.0 & 1.40\\
\hline
\end{tabular}
\end{table}

The angular integral is checked with 128, 256, and 512 nodes
and adaptive quadrature. The incident-amplitude phases are
checked before selecting the circular state, and the resonant
numerator is checked through a separate algebraic representation.
Increasing the photon-energy grid to 4801 points and the
depth quadrature to 256 nodes, interpolating the fixed base,
changes the formal full-band fraction by less than
$3.9\times10^{-9}$ relative to the 512-angle calculation.
These are numerical checks, not estimates of physical uncertainty.

The domain restriction is consequential. For final $n=0$,
the maximum outgoing transverse energy is
$E_{{\rm sc},\perp}^{\max}=m_ec^2[\sqrt{1+2E/(m_ec^2)}-1]$.
It exceeds the lowest pair threshold in the energy band used
here. At the resonance, restricting both outgoing polarizations
to the conservative common domain
$E_{\rm sc}\sin\theta_{\rm sc}<2m_ec^2$ retains only
14.4 per cent of the formal cross section. Using the
polarization-dependent thresholds $2m_ec^2$ and
$(1+a)m_ec^2$ retains 57.2 per cent; this does not supply
the excluded channels or account for photon dispersion.
Consequently, the normalization agreement and modest
formal transmission change do not certify the full physical
opacity. The reference tables remain results for the
explicitly prescribed kernel. For the separate final-$n=1$
diagnostic in 12.2--18~MeV, the corresponding maximum is
$m_ec^2[\sqrt{1+2E/(m_ec^2)}-a]\leq1.65m_ec^2$,
below the lowest pair threshold.

\subsection{Galactic luminosity and primary-pair estimate}
\label{app:galactic_benchmark}

The Galactic estimate uses independently implemented deterministic
quadratures and the parameters in Section~\ref{sec:galactic_benchmark}.
It is separate from the archived collisional base. The emitted
angular distribution is equation~\eqref{eq:normalized_angular_probability},
with $\gamma=1$ and $w_+=w_-=1/2$. The Sokolov--Ternov kernel
is evaluated in each scatterer's rest frame, with the incident
flux factor $(1-\beta)$ and the mode-dependent outgoing-angle
restrictions stated in that subsection. For the emitted helicity,
electrons select $2\sigma_{(1)}$ and positrons $2\sigma_{(2)}$.
The archived primary-pair distributions are charge symmetric,
so their combined opacity is unchanged by this helicity
selection at a fixed photon energy. In the monochromatic control,
all pair scatterers are below the final-$n=1$ Compton threshold;
recoil electrons reach it only at a zero-phase-space endpoint.
Natural broadening can sample above-threshold configurations.
Those additional final-state channels are not included in this
partial-$n=0$ opacity estimate.

To control the monochromatic approximation, write the initial
level energy as $(a+r)m_ec^2$, where $r$ is its energy defect,
not a change in $B$ or in the particle mass. Each spin has the
normalized, truncated leading-pole profile
\begin{equation}
\begin{gathered}
\rho_s(r)=\frac{h_s}{2\arctan(r_{\max}/h_s)(r^2+h_s^2)},\\
h_s=\frac{\Gamma_{E,s}}{2m_ec^2},\qquad |r|\leq r_{\max}.
\end{gathered}
\label{eq:natural_level_profile}
\end{equation}
The angular residues remain at the level centre, with the
normalized law $P(u;b)$ and equal spin-event weights. Setting
$\alpha=a+r$ and $u=\cos\theta_\ast$, photon energy and recoil
are correlated by energy and parallel-momentum conservation:
\begin{equation}
\begin{gathered}
\epsilon(\alpha,u)=\frac{\alpha^2-1}
{\alpha+\sqrt{1+(\alpha^2-1)u^2}},\\
\frac{p_{\parallel,f}}{m_ec}=-u\epsilon,\qquad
\gamma_f=\sqrt{1+u^2\epsilon^2}.
\end{gathered}
\label{eq:natural_correlated_recoil}
\end{equation}
Here $\epsilon=E/(m_ec^2)$ and $\alpha=\epsilon+\gamma_f$.
On axis, $\phi(E)=\sum_s w_s\rho_s[r(E)]|dr/dE|$, with
$E=m_ec^2(\alpha^2-1)/(2\alpha)$. Integrating over $\rho_s$
also gives the recoil source used in the finite-age ballistic solution.
For numerical integration, recoil rapidity $y$ gives
$u=-\sinh y/(\alpha-\cosh y)$ and
$|du/dy|=(\alpha\cosh y-1)/(\alpha-\cosh y)^2$,
with $|y|\leq\ln\alpha$. The same transport and photon flight
time as in the monochromatic control are retained.

The level widths 6.24 and 8.38~keV correspond to axial emitted
widths of approximately 3.19 and 4.28~keV, since
$dE_0/d\mathcal E_{i,\ast}=(1+b)/(1+2b)$ at the level centre.
Their smallness relative to 1.70~MeV alone does not establish
insensitivity of resonant transmission. The calculation retains
the joint emission--recoil profile instead of broadening only
the test photons. The primary-pair birth source below is held
fixed at its monochromatic value; its scattering opacity is
reevaluated at each photon energy. This is a leading-pole
profile test with fixed angular residues, not a complete
spectral calculation of pair production or distant line wings.

For a converting O-mode photon, write
$\epsilon=E/(m_ec^2)$, $u=\cos\theta$, and
$\epsilon_\perp=\epsilon\sqrt{1-u^2}>2$.
The two ground-state lepton roots satisfy
\begin{equation}
\begin{aligned}
\gamma_\pm&=\frac{\epsilon}{2}(1\pm u v_0),\\
\frac{p_{\parallel,\pm}}{m_ec}&=\frac{\epsilon}{2}(u\pm v_0),\qquad
v_0=\sqrt{1-\frac{4}{\epsilon_\perp^2}}.
\end{aligned}
\label{eq:galactic_pair_roots}
\end{equation}
Here $v_0$ is the lepton speed in units of $c$ in the frame where
that photon's parallel momentum vanishes.

Let $d\Gamma_{\zeta,\mathrm O}/du$ and
$d\Gamma_{\zeta,\mathrm X}/du$ be the polarization-resolved decay
rates for initial spin $\zeta$, with
$\Gamma_{\zeta,\mathrm{tot}}=\int_{-1}^{1}
(d\Gamma_{\zeta,\mathrm O}/du+d\Gamma_{\zeta,\mathrm X}/du)\,du$.
The O-mode probability per total excitation and the converted
fraction are
\begin{equation}
\begin{aligned}
P_{\mathrm O}(u)&=\sum_\zeta w_\zeta
\frac{d\Gamma_{\zeta,\mathrm O}/du}{\Gamma_{\zeta,\mathrm{tot}}},\\
f_\pm&=\int_{\epsilon(u)\sqrt{1-u^2}>2}P_{\mathrm O}(u)\,du.
\end{aligned}
\label{eq:galactic_pair_fraction}
\end{equation}
For $w_+=w_-=1/2$, these
rates give $P_{\mathrm O}(u)=P(u;b)/2$, where $P(u;b)$ is
the polarization-summed angular law in
equation~\eqref{eq:normalized_angular_probability}.
Thus the O mode is not normalized separately to unity.
Under the adopted prompt-conversion prescription, the integral
gives $f_\pm=0.428$ pairs per excitation and
$\dot N_\pm=\dot N_{\rm exc}f_\pm$.
Both charged roots contribute to scattering, and their finite-age
ballistic distributions are integrated along each photon
trajectory; a single screen factor is not used.

The central profile calculation takes
$r_{\max}=64\max(h_s)$ and renormalizes each spin profile
within that interval. It uses 128 profile-energy nodes,
11240 recoil-rapidity nodes, 7936 pair-lepton nodes, 648 depth
nodes, 108 time nodes, and 256 outgoing-angle nodes per
allowed interval. Refinement changes the luminosities by less
than $4.8\times10^{-6}$ relatively. The broadened photon and
recoil distributions integrate to unity within $3\times10^{-13}$.
These are quadrature checks on prescribed profiles and
populations, not physical uncertainties.

Varying the profile cut to $r_{\max}=R\max(h_s)$ with
$R=32$, 64, and 128 gives luminosities with primary pairs of
$1.95$, $1.97$, and $1.99\times10^{37}\ {\rm erg\,s^{-1}}$,
respectively. The excluded Lorentzian probability before
renormalization is 1.73, 0.867, and 0.434 per cent.
The approximately 1.9 per cent span tests sensitivity to
these cuts, not a rigorous bound on unmodelled wings.
Together with the 11 per cent change from the circular
monochromatic result, this supports quoting a local scale
of approximately $2.0\times10^{37}\ {\rm erg\,s^{-1}}$
under the stated partial-opacity and fixed-pair-source assumptions.

As a separate angular check, finite-field splitting amplitudes
in the low-transverse-energy limit \citep{2019MNRAS.486.3327H}
give $\tau_{\mathrm{X}\to\mathrm{OO}}\simeq1.3\times10^{-3}$
for a pure X-mode photon at $2^\circ$ to the field crossing the full
50-m layer. This does not recalculate oblique Compton transport.
The independent implementations, quadrature outputs, and
validation records are available upon reasonable request.
The energy-budget and photon-count estimates are given in
Sections~\ref{sec:galactic_benchmark}
and~\ref{sec:observational_scaling}, respectively.

% REVTeX selects apsrev4-2 and writes its bibliography controls.
\bibliography{references_ADS}

@ARTICLE{2014PhRvD..90d3014G,
       author = {{Gonthier}, Peter L. and {Baring}, Matthew G. and {Eiles}, Matthew T. and {Wadiasingh}, Zorawar and {Taylor}, Caitlin A. and {Fitch}, Catherine J.},
        title = "{Compton scattering in strong magnetic fields: Spin-dependent influences at the cyclotron resonance}",
      journal = {\prd},
         year = 2014,
        month = aug,
       volume = {90},
       number = {4},
          eid = {043014},
        pages = {043014},
          doi = {10.1103/PhysRevD.90.043014},
archivePrefix = {arXiv},
       eprint = {1408.2146},
 primaryClass = {astro-ph.HE},
       adsurl = {https://ui.adsabs.harvard.edu/abs/2014PhRvD..90d3014G}
}

@ARTICLE{2005ApJ...630..430B,
       author = {{Baring}, Matthew G. and
                 {Gonthier}, Peter L. and
                 {Harding}, Alice K.},
        title = "{Spin-Dependent Cyclotron Decay Rates in Strong Magnetic Fields}",
      journal = {\apj},
         year = 2005,
        month = sep,
       volume = {630},
        pages = {430--440},
          doi = {10.1086/431895},
archivePrefix = {arXiv},
       eprint = {astro-ph/0505327},
       adsurl = {https://ui.adsabs.harvard.edu/abs/2005ApJ...630..430B}
}

@ARTICLE{2024Sci...385..452R,
       author = {{Ravasio}, Maria Edvige and
                 {Salafia}, Om Sharan and
                 {Oganesyan}, Gor and
                 {Mei}, Alessio and
                 {Ghirlanda}, Giancarlo and
                 {Ascenzi}, Stefano and
                 {Banerjee}, Biswajit and
                 {Macera}, Samanta and
                 {Branchesi}, Marica and
                 {Jonker}, Peter G. and
                 {Levan}, Andrew J. and
                 {Malesani}, Daniele B. and
                 {Mulrey}, Katharine B. and
                 {Giuliani}, Andrea and
                 {Celotti}, Annalisa and
                 {Ghisellini}, Gabriele},
        title = "{A mega--electron volt emission line in the spectrum of a gamma-ray burst}",
      journal = {Science},
         year = 2024,
        month = jul,
       volume = {385},
       number = {6707},
        pages = {452--455},
          doi = {10.1126/science.adj3638},
archivePrefix = {arXiv},
       eprint = {2303.16223},
 primaryClass = {astro-ph.HE},
       adsurl = {https://ui.adsabs.harvard.edu/abs/2024Sci...385..452R}
}

@ARTICLE{2025ApJ...991..178H,
       author = {{Harding}, Alice K. and
                 {Wadiasingh}, Zorawar and
                 {Baring}, Matthew G.},
        title = "{Pair Cascades in Magnetar Magnetospheres}",
      journal = {\apj},
         year = 2025,
        month = oct,
       volume = {991},
       number = {2},
          eid = {178},
        pages = {178},
          doi = {10.3847/1538-4357/adfa06},
archivePrefix = {arXiv},
       eprint = {2508.11552},
 primaryClass = {astro-ph.HE},
       adsurl = {https://ui.adsabs.harvard.edu/abs/2025ApJ...991..178H}
}

@ARTICLE{1988Natur.335..234M,
       author = {{Murakami}, T. and {Fujii}, M. and
                 {Hayashida}, K. and {Itoh}, M. and
                 {Nishimura}, J. and {Yamagami}, T. and
                 {Conner}, J. P. and {Evans}, W. D. and
                 {Fenimore}, E. E. and {Klebesadel}, R. W. and
                 {Yoshida}, A. and {Kondo}, I. and {Kawai}, N.},
        title = "{Evidence for cyclotron absorption from spectral
                  features in gamma-ray bursts seen with Ginga}",
      journal = {Nature},
         year = 1988,
       volume = {335},
        pages = {234--235},
          doi = {10.1038/335234a0},
       adsurl = {https://ui.adsabs.harvard.edu/abs/1988Natur.335..234M}
}

@ARTICLE{1989ApJ...344L...1A,
       author = {{Alexander}, S. G. and {M{\'e}sz{\'a}ros}, P.},
        title = "{Formation of Cyclotron Lines in Gamma-Ray Burst Spectra}",
      journal = {\apjl},
         year = 1989,
       volume = {344},
        pages = {L1--L4},
          doi = {10.1086/185516},
       adsurl = {https://ui.adsabs.harvard.edu/abs/1989ApJ...344L...1A}
}

@ARTICLE{1991PhRvL..66.1395M,
       author = {{Miller}, Guy S. and {Epstein}, Richard I. and
                 {Nolta}, James P. and {Fenimore}, Edward E.},
        title = "{Cyclotron lines in $\gamma$-ray burst spectra:
                  Absorption in a radiation-driven wind}",
      journal = {Physical Review Letters},
         year = 1991,
       volume = {66},
       number = {11},
        pages = {1395--1397},
          doi = {10.1103/PhysRevLett.66.1395},
       adsurl = {https://ui.adsabs.harvard.edu/abs/1991PhRvL..66.1395M}
}

@ARTICLE{1998ApJ...493..154I,
       author = {{Isenberg}, Michael and {Lamb}, D. Q. and
                 {Wang}, John C. L.},
        title = "{Cyclotron Line Formation in a Radiation-driven Outflow}",
      journal = {\apj},
         year = 1998,
       volume = {493},
        pages = {154--174},
          doi = {10.1086/305124},
archivePrefix = {arXiv},
       eprint = {astro-ph/9707224},
       adsurl = {https://ui.adsabs.harvard.edu/abs/1998ApJ...493..154I}
}

@ARTICLE{1999ApJ...524..772F,
       author = {{Freeman}, P. E. and {Lamb}, D. Q. and
                 {Wang}, J. C. L. and {Wasserman}, I. and
                 {Loredo}, T. J. and {Fenimore}, E. E. and
                 {Murakami}, T. and {Yoshida}, A.},
        title = "{Resonant Cyclotron Radiation Transfer Model Fits
                  to Spectra from Gamma-Ray Burst GRB 870303}",
      journal = {\apj},
         year = 1999,
       volume = {524},
        pages = {772--792},
archivePrefix = {arXiv},
       eprint = {astro-ph/9906395},
       adsurl = {https://ui.adsabs.harvard.edu/abs/1999ApJ...524..772F}
}

@ARTICLE{2001ApJ...560..384Z,
       author = {{Zane}, Silvia and {Turolla}, Roberto and
                 {Stella}, Luigi and {Treves}, Aldo},
        title = "{Proton Cyclotron Features in Thermal Spectra
                  of Ultramagnetized Neutron Stars}",
      journal = {\apj},
         year = 2001,
       volume = {560},
        pages = {384--389},
          doi = {10.1086/322360},
archivePrefix = {arXiv},
       eprint = {astro-ph/0103316},
       adsurl = {https://ui.adsabs.harvard.edu/abs/2001ApJ...560..384Z}
}

@ARTICLE{2002ApJ...574L..51I,
       author = {{Ibrahim}, Alaa I. and {Safi-Harb}, Samar and
                 {Swank}, Jean H. and {Parke}, William and
                 {Zane}, Silvia and {Turolla}, Roberto},
        title = "{Discovery of Cyclotron Resonance Features
                  in the Soft Gamma Repeater SGR 1806-20}",
      journal = {\apjl},
         year = 2002,
       volume = {574},
        pages = {L51--L55},
          doi = {10.1086/342366},
archivePrefix = {arXiv},
       eprint = {astro-ph/0210513},
       adsurl = {https://ui.adsabs.harvard.edu/abs/2002ApJ...574L..51I}
}

@ARTICLE{2006ApJ...637..466N,
       author = {{Niemiec}, Jacek and {Bulik}, Tomasz},
        title = "{Radiation Spectra and Polarization in Magnetar Bursts}",
      journal = {\apj},
         year = 2006,
       volume = {637},
        pages = {466--478},
          doi = {10.1086/498254},
archivePrefix = {arXiv},
       eprint = {astro-ph/0502431},
       adsurl = {https://ui.adsabs.harvard.edu/abs/2006ApJ...637..466N}
}

@ARTICLE{2007Ap&SS.308..109B,
       author = {{Baring}, Matthew G. and {Harding}, Alice K.},
        title = "{Resonant Compton upscattering in anomalous X-ray pulsars}",
      journal = {Astrophysics and Space Science},
         year = 2007,
       volume = {308},
        pages = {109--118},
          doi = {10.1007/s10509-007-9326-x},
archivePrefix = {arXiv},
       eprint = {astro-ph/0610382},
       adsurl = {https://ui.adsabs.harvard.edu/abs/2007Ap&SS.308..109B}
}

@ARTICLE{2008MNRAS.386.1527N,
       author = {{Nobili}, Luciano and {Turolla}, Roberto and
                 {Zane}, Silvia},
        title = "{X-ray spectra from magnetar candidates --
                  I. Monte Carlo simulations in the non-relativistic regime}",
      journal = {\mnras},
         year = 2008,
       volume = {386},
        pages = {1527--1542},
          doi = {10.1111/j.1365-2966.2008.13125.x},
       adsurl = {https://ui.adsabs.harvard.edu/abs/2008MNRAS.386.1527N}
}

@ARTICLE{2000ApJ...540..907G,
  author = {{Gonthier}, Peter L. and
            {Harding}, Alice K. and
            {Baring}, Matthew G. and
            {Costello}, Rachel M. and
            {Mercer}, Cassandra L.},
  title = "{Compton Scattering in Ultra-Strong Magnetic Fields:
            Numerical and Analytical Behavior in the Relativistic Regime}",
  journal = {The Astrophysical Journal},
  year = {2000},
  volume = {540},
  pages = {907--922},
  doi = {10.1086/309357},
  archivePrefix = {arXiv},
  eprint = {astro-ph/0005072},
  adsurl = {https://ui.adsabs.harvard.edu/abs/2000ApJ...540..907G}
}

@ARTICLE{2007arXiv0706.3578L,
  author = {{Lyubarsky}, Yury and {Eichler}, David},
  title = "{On the corona of magnetars}",
  journal = {ArXiv e-prints},
  year = {2007},
  eid = {arXiv:0706.3578},
  archivePrefix = {arXiv},
  eprint = {0706.3578},
  primaryClass = {astro-ph},
  doi = {10.48550/arXiv.0706.3578},
  adsurl = {https://ui.adsabs.harvard.edu/abs/2007arXiv0706.3578L}
}

@ARTICLE{1969ApJ...157..869G,
       author = {{Goldreich}, Peter and {Julian}, William H.},
        title = "{Pulsar Electrodynamics}",
      journal = {\apj},
         year = 1969,
        month = aug,
       volume = {157},
        pages = {869},
          doi = {10.1086/150119},
       adsurl = {https://ui.adsabs.harvard.edu/abs/1969ApJ...157..869G}
}

@ARTICLE{2022GCN.32648....1D,
       author = {{de Ugarte Postigo}, A. and {Izzo}, L. and {Pugliese}, G. and {Xu}, D. and {Schneider}, B. and {Fynbo}, J.~P.~U. and {Tanvir}, N.~R. and {Malesani}, D.~B. and {Saccardi}, A. and {Kann}, D.~A. and {Wiersema}, K. and {Gompertz}, B.~P. and {Thoene}, C.~C. and {Levan}, A.~J. and {Stargate Collaboration}},
        title = "{GRB 221009A: Redshift from X-shooter/VLT}",
      journal = {GRB Coordinates Network},
         year = 2022,
        month = oct,
       volume = {32648},
        pages = {1},
       adsurl = {https://ui.adsabs.harvard.edu/abs/2022GCN.32648....1D}
}

@ARTICLE{2024SCPMA..6789511Z,
       author = {{Zhang}, Yan-Qiu and {Xiong}, Shao-Lin and {Mao}, Ji-Rong and {Zhang}, Shuang-Nan and {Xue}, Wang-Chen and {Zheng}, Chao and {Liu}, Jia-Cong and {Zhang}, Zhen and {Wang}, Xi-Lu and {Ge}, Ming-Yu and {Yi}, Shu-Xu and {Song}, Li-Ming and {An}, Zheng-Hua and {Cai}, Ce and {Li}, Xin-Qiao and {Peng}, Wen-Xi and {Tan}, Wen-Jun and {Wang}, Chen-Wei and {Wen}, Xiang-Yang and {Wang}, Yue and {Xiao}, Shuo and {Zhang}, Fan and {Zhang}, Peng and {Zheng}, Shi-Jie},
        title = "{Observation of spectral lines in the exceptional GRB 221009A}",
      journal = {Science China Physics, Mechanics, and Astronomy},
         year = 2024,
        month = aug,
       volume = {67},
       number = {8},
          eid = {289511},
        pages = {289511},
          doi = {10.1007/s11433-023-2381-0},
archivePrefix = {arXiv},
       eprint = {2403.12851},
 primaryClass = {astro-ph.HE},
       adsurl = {https://ui.adsabs.harvard.edu/abs/2024SCPMA..6789511Z}
}

@ARTICLE{2001ApJ...552L..35Z,
  author = {{Zhang}, Bing and {M{\'e}sz{\'a}ros}, Peter},
  title = {Gamma-Ray Burst Afterglow with Continuous Energy Injection: Signature of a Highly Magnetized Millisecond Pulsar},
  journal = {\apjl},
  year = {2001},
  volume = {552},
  pages = {L35--L38},
  doi = {10.1086/320255},
  eprint = {astro-ph/0011133},
  archivePrefix = {arXiv}
}

@ARTICLE{2019MNRAS.486.3327H,
  author = {{Hu}, Kun and {Baring}, Matthew G. and {Wadiasingh}, Zorawar and {Harding}, Alice K.},
  title = {Opacities for photon splitting and pair creation in neutron star magnetospheres},
  journal = {\mnras},
  year = {2019},
  volume = {486},
  pages = {3327--3349},
  doi = {10.1093/mnras/stz995},
  eprint = {1904.03315},
  archivePrefix = {arXiv}
}

@ARTICLE{2009ApJ...702..791M,
  author = {{Meegan}, Charles and others},
  title = {The Fermi Gamma-Ray Burst Monitor},
  journal = {\apj},
  year = {2009},
  volume = {702},
  pages = {791--804},
  doi = {10.1088/0004-637X/702/1/791},
  eprint = {0908.0450},
  archivePrefix = {arXiv}
}

@ARTICLE{1981Natur.290..378M,
  author = {{Mazets}, E. P. and {Golenetskii}, S. V. and {Aptekar'}, R. L. and {Gur'yan}, Yu. A. and {Il'inskii}, V. N.},
  title = {Cyclotron and annihilation lines in gamma-ray bursts},
  journal = {\nat},
  year = {1981},
  volume = {290},
  pages = {378--382},
  doi = {10.1038/290378a0}
}

\end{document}